\documentclass[11pt,a4paper]{article}

\usepackage[utf8]{inputenc}
\usepackage[T1]{fontenc}
\usepackage{lmodern}
\usepackage[margin=2.5cm]{geometry}
\usepackage{amsmath,amssymb,amsfonts}
\usepackage{graphicx}
\usepackage{xcolor}
\usepackage{booktabs}
\usepackage{subcaption}
\usepackage[colorlinks=true,
            linkcolor=blue!60!black,
            citecolor=blue!60!black,
            urlcolor=blue!60!black]{hyperref}
\usepackage{orcidlink}
\usepackage{cleveref}

\numberwithin{equation}{section}

\newcommand{\rh}{r_h}
\newcommand{\TE}{T_{\rm EGUP}}
\newcommand{\SE}{S_{\rm EGUP}}
\newcommand{\CE}{C_{\rm EGUP}}

\title{Phase structure and path-dependent scaling of the
Kehagias--Sfetsos black hole with minimal length and
minimal momentum}

\makeatletter
\long\def\author#1{\gdef\@author{#1}}
\makeatother
\author{%
\begin{minipage}{0.98\textwidth}
\centering
\normalsize

\href{mailto:ulassaka@istanbul.edu.tr}
{\textcolor{black}{Erdin\c{c} Ula\c{s} Saka}}%
\,\orcidlink{0000-0001-5531-9252}$^{1}$,
\quad
\href{mailto:bekir.lutfuoglu@uhk.cz}
{\textcolor{black}{Bekir Can L\"utf\"uo\u{g}lu}}%
\,\orcidlink{0000-0001-6467-5005}$^{2,3,*}$,
\quad
\href{mailto:shermatov.abubakir98@gmail.com}
{\textcolor{black}{Abubakir Shermatov}}%
\,\orcidlink{0009-0009-4044-4507}$^{4,5}$,
\\[6pt]
\href{mailto:nuraliyevf@mail.ru}
{\textcolor{black}{Farhod Nuraliev}}%
\,\orcidlink{0009-0009-1711-2088}$^{6}$,
\quad and \quad
\href{mailto:sh.jumaniyozov@newuu.uz}
{\textcolor{black}{Shokhzod Jumaniyozov}}%
\,\orcidlink{0009-0009-6254-5608}$^{7}$

\vspace{12pt}

\small

$^{1}$Istanbul University, Istanbul, Turkey
\\[3pt]
$^{2}$Department of Physics, Faculty of Science,
University of Hradec Kr\'alov\'e,\\
Rokitansk\'eho 62/26, 500 03 Hradec Kr\'alov\'e,
Czech Republic
\\[3pt]
$^{3}$Department of Exact Sciences Mamun University,
Bolkhovuz Street 2, Khiva 220900, Uzbekistan
\\[3pt]
$^{4}$Institute of Theoretical Physics,
National University of Uzbekistan,
Tashkent 100174, Uzbekistan
\\[3pt]
$^{5}$Tashkent State Technical University,
Tashkent 100095, Uzbekistan
\\[3pt]
$^{6}$Tashkent International University,
Little Ring Road 7, Tashkent 100115, Uzbekistan
\\[3pt]
$^{7}$Kimyo International University in Tashkent,
Shota Rustaveli Street 156,
Tashkent 100121, Uzbekistan
\\ [3pt]

$^{*}$Corresponding author:
\href{mailto:bekir.lutfuoglu@uhk.cz}
{\texttt{bekir.lutfuoglu@uhk.cz}}

\end{minipage}%
}

\date{\today}

\begin{document}

\maketitle

\begin{abstract}

We investigate the phase structure of the Kehagias--Sfetsos black hole using an effective temperature obtained from the full extended generalized uncertainty relation. The relative magnitudes of the extremal radius and the minimum position uncertainty distinguish three regimes. We show that the heat capacity has at most three distinct Davies points. When the extremal configuration is accessible and the minimum momentum is nonzero, two simple Davies points guarantee a unique crossing of the small and large black hole free energies. When the minimum radius exceeds the extremal radius, three Davies points may occur without such a crossing. We also find that the crossing of the two locally stable interior branches can disappear while their entropy difference and the associated latent heat remain finite. Near the merger of three Davies points, the differences in horizon radius and entropy between the two interior minima and the associated latent heat vanish at a rate that depends on the path in the deformation parameter space. Writing $A=\alpha/\omega$ and $B=\beta\omega$, we consider paths $B-B_{\min}(A)=K(A_\dagger-A)^\rho$ above the lower coalescence curve. For $K>0$, the common exponent is $\gamma=\rho/2-1/4$ for $\rho>3/2$. Numerical solutions of the coexistence equations confirm this result. At the merger of the three Davies points, the free energy has a stationary point of inflection. Thus, the vanishing of the latent heat alone does not establish the existence of a stable critical configuration.
\end{abstract}

\vspace{0.2cm}


\section{Introduction} \label{sec:intro}

The thermodynamic behaviour of a black hole depends
considerably on the variation of its Hawking temperature with the horizon radius. For a Schwarzschild black hole, the temperature increases continuously as the mass decreases, and the heat capacity is negative throughout the evaporation process. On the other hand, for black holes admitting an extremal configuration, the temperature may reach a maximum at a finite horizon radius and subsequently decrease to zero. In such a case, the heat capacity changes sign through a divergence, allowing a locally stable branch of small black holes to exist. The thermodynamic interpretation of these divergences dates back to the pioneering work of Davies~\cite{Davies1977}.

An asymptotically flat black hole exhibiting such a behaviour was obtained by Kehagias and Sfetsos~\cite{KS2009} within the framework of the deformed Ho\v{r}ava--Lifshitz (HL) gravity~\cite{Horava2009}. In this theory, space and time undergo anisotropic scaling transformations at high energies. The Kehagias--Sfetsos (KS) solution approaches the Schwarzschild geometry at large distances, while the deviations from the latter become appreciable in the vicinity of the black hole. Depending on the mass and the HL parameter $\omega$, the solution admits two horizons which coincide at a finite value of the mass. Shortly after the introduction of this solution, its thermodynamic properties and its extremal configuration were investigated in Refs.~\cite{Myung2009, LeeKimMyung2010}.

The phase structure of the KS black hole has subsequently been studied from several points of view. Wei et al.~\cite{Wei2012} examined the divergences of the thermodynamic response functions and their relation to the singularities of the thermodynamic curvature. Janke et al.~\cite{Janke2010} addressed the same problem within the framework of geometrothermodynamics. Eune et al.~\cite{Eune2013} considered the KS black hole enclosed in a finite isothermal cavity and investigated its local temperature, heat capacity and free energy. In their treatment, the presence of the cavity allows locally stable small and large black holes to exist at the same temperature. In particular, the stability of the large black hole branch depends on the additional length scale introduced by the cavity.

A different modification of black hole thermodynamics arises when the Heisenberg uncertainty principle (HUP) is extended to incorporate a minimum measurable length. Such an extension can be achieved by introducing a term quadratic in the momentum uncertainty, leading to the generalized uncertainty principle (GUP)~\cite{KMM1995}. Adler et al.~\cite{ACS2001} investigated the consequences of the GUP for the final stage of black hole evaporation and discussed the possibility of the formation of a black hole remnant. Subsequently, the effects of a minimum length on the Hawking temperature, entropy, heat capacity and phase transitions of black holes were studied by several authors~\cite{MedvedVagenas2004, MyungKimPark2007, XiangWen2009, MaLiuGUP}.

Among the GUP corrections to the thermodynamic
quantities of black holes, the logarithmic correction
to the Bekenstein--Hawking entropy has received
considerable attention. The KS black hole is of
particular interest in this respect, since its entropy
already contains a logarithmic contribution when
obtained by integrating the first law with the mass
parameter of the KS solution. Myung~\cite{Myung2010}
pointed out the similarity between the entropy of the
KS black hole and that of the GUP corrected Schwarzschild
black hole. A possible connection between the GUP
and HL gravity was also investigated at the level
of the graviton propagator~\cite{Myung2009GUP}.
Furthermore, Fu et al.~\cite{Fu2020} examined the
GUP corrections to the entropy of the KS black hole
by employing the tunnelling method.

These observations naturally raise a question.
When the KS geometry and the GUP are considered
simultaneously, how do their respective contributions
to the logarithmic term in the entropy compare?
In particular, if these contributions have opposite
signs, can they cancel each other, and does such
a cancellation survive beyond the first-order
approximation?

The uncertainty relation can also be modified by
introducing a term quadratic in the position
uncertainty. The resulting extended uncertainty
principle (EUP) leads to a minimum momentum.
Its relation to the geometry of de Sitter and
anti-de Sitter spacetimes, as well as its implications
for black hole thermodynamics, has been discussed
in Refs.~\cite{BolenCavaglia2005,Park2008,Mignemi2010}.
The contribution of this term becomes increasingly
important as the horizon radius grows. Consequently,
even a small deformation of the uncertainty relation
may considerably alter the thermal behaviour of
large black holes.

In this context, \"Okc\"u and
Aydiner~\cite{OkcuAydiner2022} investigated the
effects of the EUP on the phase transitions of
the Reissner--Nordstr\"om and Schwarzschild black
holes. They showed that the introduction of a
minimum momentum gives rise to thermodynamic
behaviour similar to that encountered in
asymptotically anti-de Sitter spacetimes.
This observation is particularly relevant to
the KS black hole, since its undeformed temperature
already possesses a maximum. One may therefore
expect that the introduction of a minimum momentum
will give rise to an additional extremum of the
temperature and, consequently, to another locally
stable black hole branch.

Both a minimum length and a minimum momentum can
be incorporated into the same uncertainty
relation~\cite{KempfQFT1997,Kempf1997}. The resulting
extended generalized uncertainty principle (EGUP)
contains two deformation parameters, which we denote
by $\beta$ and $\alpha$, respectively.
Tan~\cite{Tan2025} investigated the EGUP corrections
to the thermodynamic properties of a
Reissner--Nordstr\"om anti-de Sitter black hole
surrounded by quintessence matter. In our recent
work~\cite{SakaLutfuoglu2026}, we examined the
thermodynamics of five-dimensional
Einstein--Gauss--Bonnet black holes in the presence
of both deformations. We found that the reality
condition imposed by the EGUP may lead to two
disconnected intervals of admissible horizon radii.
Moreover, the heat capacity may approach zero from
the negative side at a finite temperature. The
latter observation suggests that the thermodynamic
stability of the minimum mass configuration deserves
a separate investigation.

Unlike the Schwarzschild black hole, the KS black
hole possesses a minimum outer horizon radius even
in the absence of a deformation of the uncertainty
relation. The EGUP introduces a second lower bound
on the horizon radius. Depending on the relative
magnitudes of these two length scales, the extremal
configuration of the KS black hole may or may not
be accessible. At the other end of the admissible
interval, the minimum momentum modifies the
asymptotic behaviour of the temperature. It is
therefore of interest to investigate how the
simultaneous presence of these two deformations
affects the number and nature of the extrema of
the Hawking temperature.

The occurrence of several extrema in the temperature
also raises a question concerning their thermodynamic
interpretation. The existence of locally stable black
holes of different horizon radii at the same
temperature does not necessarily imply that the
corresponding free energies become equal. The
swallowtail structure of the free energy associated
with a first-order phase transition is well known
from the thermodynamics of charged anti-de Sitter
black holes~\cite{Chamblin1999}.
A similar swallowtail structure, accompanied by
multiple divergences of the heat capacity, has
recently been observed in Lorentz-violating ModMax
black holes in Kalb--Ramond gravity~\cite{SekhmaniModMax2025}.
The coexistence of small and large black holes
has also been examined by employing Maxwell's
equal area construction in the temperature--entropy
plane~\cite{Spallucci2013}.
In the presence of a minimum length, Ma and
Liu~\cite{MaLiuGUP} obtained several apparent
critical points in the thermodynamics of
GUP-corrected charged anti-de Sitter black holes.
Furthermore, Dolan et al.~\cite{Dolan2014}
demonstrated the occurrence of nonstandard critical
behaviour in their investigation of isolated
critical points in Lovelock gravity.
More recently, Sekhmani et al.~\cite{Sekhmani2025}
employed thermodynamic topology and Ruppeiner
geometry to investigate the influence of the
coupling parameter on the phase structure and
critical behaviour of regularized Maxwell black holes.

In view of these studies, a question naturally arises.
Does the disappearance of the entropy discontinuity
and the latent heat at the merger of the Davies
points necessarily imply that the limiting black
hole configuration is thermodynamically stable?
A further question concerns the rate at which the
two coexisting black holes approach each other.
In particular, when two independent deformation
parameters are present, does this rate depend on
the path followed in the parameter space?

In the present work, we address these questions
by investigating the thermodynamic properties of
the KS black hole in the presence of a minimal
length and a minimal momentum. We keep the background
geometry unchanged and introduce the EGUP correction
to the Hawking temperature through the ratio of
the momentum uncertainties obtained from the EGUP
and the HUP. We regard $\omega$, $\alpha$ and $\beta$
as independent phenomenological parameters. A possible
microscopic relation between the deformation of the
geometry and that of the uncertainty principle is
beyond the scope of the present investigation.

Throughout our analysis, we employ the full solution
of the saturated EGUP. The reason for doing so is
that an expansion in $\beta/r_h^2$ becomes unreliable
in the vicinity of the minimum length, whereas an
expansion in $\alpha r_h^2$ restricts the range of
large horizon radii that can be investigated. As
we shall see, both regions play an essential role
in determining the phase structure of the KS black
hole.

We obtain analytical expressions for the entropy
and heat capacity and determine the number of
Davies points in the deformation parameter space.
We show that at most three distinct Davies points
can occur and derive the conditions under which
two or all three of them coalesce. Subsequently,
we examine the Helmholtz free energies of the
locally stable configurations and establish the
conditions for the coexistence of small and large
black holes.

Particular attention is paid to the disappearance
of the swallowtail structure of the free energy.
We find that the intersection of the two locally
stable branches may disappear either at a finite
latent heat or when the two coexisting horizon
radii approach each other. In the latter case,
we derive the scaling laws for the horizon radius
difference, the entropy discontinuity and the
latent heat. In the vicinity of
the merger of three Davies points, the corresponding
exponents may depend on the path along which the
deformation parameters approach their limiting
values. We obtain an analytical relation between
these exponents and the rate at which the path
approaches the coalescence curve of two Davies
points, and verify our findings numerically.

We also examine the local behaviour of the free
energy at the coalescence points. Although the
latent heat may vanish with the same exponent
at the merger of two and three Davies points,
the limiting configurations have different
thermodynamic stability properties. Finally,
we investigate the role of the minimum admissible
horizon radius in the free energy comparison and
discuss the physical implications of treating
this lower bound as a constrained thermodynamic
configuration.

The paper is organized as follows. In
Sec.~\ref{sec:ks}, we briefly review the KS
black hole and its thermodynamic properties.
In Sec.~\ref{sec:egup}, we introduce the EGUP
and describe the prescription adopted for the
effective temperature. Section~\ref{sec:thermo}
is devoted to the temperature, entropy and heat
capacity. In Sec.~\ref{sec:critical}, we classify
the Davies points and investigate the conditions
under which they coalesce. In
Sec.~\ref{sec:phase}, we examine the phase
structure, the path dependence of the scaling
exponents and the thermodynamic role of the
minimum horizon radius. Finally, we present
our conclusions in Sec.~\ref{sec:conclusions}.
\section{The Kehagias--Sfetsos black hole}
\label{sec:ks}

The KS line element reads~\cite{KS2009}
\begin{equation}
  ds^2=-f(r)\,dt^2+\frac{dr^2}{f(r)}+r^2d\Omega^2,
  \label{eq:line-element}
\end{equation}
where
\begin{equation}
  f(r)=1+\omega r^2-\omega r^2\sqrt{1+\frac{4M}{\omega r^3}} .
  \label{eq:metric}
\end{equation}
At large radii, $r\gg(M/\omega)^{1/3}$, the metric function has the expansion
\begin{equation}
  f(r)=1-\frac{2M}{r}+\frac{2M^2}{\omega r^4}
  +\mathcal{O}\!\left(\frac{M^3}{\omega^2r^7}\right).
  \label{eq:fexp}
\end{equation}
The leading deviation from the Schwarzschild form is therefore of order $r^{-4}$ and vanishes as $\omega\to\infty$. We denote the outer horizon radius by $\rh$. The condition $f(\rh)=0$ gives
\begin{equation}
  M(\rh)=\frac{\rh}{2}+\frac{1}{4\omega\rh}.
  \label{eq:mass}
\end{equation}
For fixed $\omega>0$, we have
\begin{equation}
  \frac{dM}{d\rh}
  =\frac{2\omega\rh^2-1}{4\omega\rh^2}.
\end{equation}
The mass reaches its minimum where this derivative vanishes. The corresponding extremal radius and mass are
\begin{equation}
  \begin{aligned}
    r_{\rm ext}&=\frac{1}{\sqrt{2\omega}},\\
    M_{\rm ext}&=M(r_{\rm ext})=\frac{1}{\sqrt{2\omega}}.
  \end{aligned}
\end{equation}
The two horizons coincide at $r_{\rm ext}$. At the outer horizon, $f(\rh)=0$ also implies
\begin{equation}
  \sqrt{1+\frac{4M}{\omega\rh^3}}
  =\frac{1+\omega\rh^2}{\omega\rh^2}.
\end{equation}
The Hawking temperature follows from the surface gravity, $\kappa=f'(\rh)/2$. Using the horizon relation above, we obtain
\begin{equation}
  T_0=\frac{f'(\rh)}{4\pi}
  =\frac{2\omega\rh^2-1}{8\pi\rh(1+\omega\rh^2)} .
  \label{eq:T0}
\end{equation}
The temperature vanishes at $r_{\rm ext}$ and approaches $1/(4\pi\rh)$ as $\omega\to\infty$.

Keeping $\omega$ fixed, we integrate the first law, $dS_0=dM/T_0$, and obtain
\begin{equation}
  S_0=\pi\rh^2+\frac{\pi}{\omega}
  \ln\!\left(\frac{\rh^2}{r_0^2}\right)+S_{\rm ref},
  \label{eq:S0}
\end{equation}
where $r_0$ is a reference length and $S_{\rm ref}$ is an
integration constant. A change in $r_0$ can be absorbed into
$S_{\rm ref}$. In terms of the horizon area
$\mathcal{A}=4\pi\rh^2$, the logarithmic correction to the
area law reads $(\pi/\omega)\ln(\mathcal{A}/\mathcal{A}_0)$,
where $\mathcal{A}_0=4\pi r_0^2$, in agreement with
Ref.~\cite{Myung2010}.

It is worth mentioning that the identification of the
thermodynamic energy of the KS black hole has been discussed
in the literature. In particular, Myung~\cite{MyungADM}
considered the horizon and ADM masses within the isolated
horizon approach by assuming the area law for the entropy.
In the present work, we follow Ref.~\cite{Myung2010} and
identify the mass parameter $M$ in Eq.~\eqref{eq:metric}
with the thermodynamic energy. Accordingly, the logarithmic
term in Eq.~\eqref{eq:S0} follows from the first law at
fixed $\omega$.

Differentiating $T_0$ with respect to $\rh$ gives
\begin{equation}
  \frac{dT_0}{d\rh}
  =\frac{1+5\omega\rh^2-2\omega^2\rh^4}
  {8\pi\rh^2(1+\omega\rh^2)^2}.
\end{equation}
Together with $dM/d\rh$, this yields
\begin{equation}
  C_0=\frac{dM/d\rh}{dT_0/d\rh}
  =\frac{2\pi(2\omega\rh^2-1)(1+\omega\rh^2)^2}
  {\omega(1+5\omega\rh^2-2\omega^2\rh^4)} .
  \label{eq:C0}
\end{equation}
The heat capacity diverges at
\begin{equation}
  r_*=\sqrt{\frac{5+\sqrt{33}}{4\omega}},
  \label{eq:rstar}
\end{equation}
where $T_0$ reaches its maximum. The heat capacity is positive for
$r_{\rm ext}<\rh<r_*$ and negative for $\rh>r_*$. Thus, according to
the heat capacity criterion, only the small black hole branch is locally
stable. For the Schwarzschild black hole, the heat capacity is negative
for all horizon radii.

\section{The extended generalized uncertainty principle}
\label{sec:egup}

We take the EGUP in the form~\cite{BolenCavaglia2005,Park2008,Kempf1997}
\begin{equation}
  \Delta x\,\Delta p\geq\frac{1}{2}
  \left[1+\alpha(\Delta x)^2+\beta(\Delta p)^2\right],
  \label{eq:egup}
\end{equation}
where $\alpha$ and $\beta$ are nonnegative and have dimensions of
inverse length squared and length squared, respectively.
For a quantum emitted near the horizon, we set $\Delta x=\rh$.
Saturating Eq.~\eqref{eq:egup}, we obtain
\begin{equation}
  \beta(\Delta p)^2-2\rh\Delta p+1+\alpha\rh^2=0.
\end{equation}
Of the two roots, only one reduces to $1/(2\rh)$ as both deformation
parameters tend to zero. We write this root as
\begin{equation}
  (\Delta p)_{\rm EGUP}=
  \frac{1+\alpha\rh^2}
       {\rh\left(1+\sqrt{1-\alpha\beta-\beta/\rh^2}\right)}.
  \label{eq:quad}
\end{equation}

For the KS black hole, the estimate $(\Delta p)_{\rm HUP}=1/(2\rh)$
does not reproduce the radial dependence of the Hawking temperature
in Eq.~\eqref{eq:T0}. In particular, it remains finite and nonzero
at extremality. We therefore use the ratio of the two momentum
uncertainties to correct $T_0$ and write
\begin{equation}
  \TE=T_0\,\mathcal F(\rh),\qquad
  \mathcal F(\rh)=
  \frac{(\Delta p)_{\rm EGUP}}{(\Delta p)_{\rm HUP}}
  =\frac{2(1+\alpha\rh^2)}
  {1+\sqrt{1-\alpha\beta-\beta/\rh^2}}.
  \label{eq:factor}
\end{equation}
We emphasise that Eq.~\eqref{eq:factor} is a phenomenological prescription for the temperature correction. Since the KS metric remains unchanged, the Hawking temperature calculated from the surface gravity is still given by Eq.~\eqref{eq:T0}. Here, we interpret $\TE$ as an effective temperature associated with the modified uncertainty relation. Within this effective description, we retain the mass--radius relation of the KS black hole and determine the entropy from the first law of thermodynamics using the modified temperature. The resulting phase structure should therefore be understood within the framework of this prescription. A derivation of this temperature from the propagation of quantum fields in the KS background would require a separate investigation.

To first order in
$\alpha\rh^2$ and $\beta/\rh^2$, we recover
\begin{equation}
  \mathcal F(\rh)\simeq 1+\alpha\rh^2+\frac{\beta}{4\rh^2}.
\end{equation}
Throughout our analysis, we identify the position
uncertainty of the emitted particle with the outer
horizon radius, $\Delta x=r_h$. We shall examine
the consequences of a more general choice,
$\Delta x=nr_h$ with $n>0$, in
Sec.~\ref{sec:localization}.

For Eq.~\eqref{eq:quad} to have a real solution at a finite radius,
we must have $\alpha\beta<1$ and
\begin{equation}
  \rh\geq r_{\rm EGUP}=\sqrt{\frac{\beta}{1-\alpha\beta}}.
  \label{eq:regup}
\end{equation}
On the other hand, the outer horizon satisfies $\rh\geq r_{\rm ext}$.
Hence, the lower limit on $\rh$ is
\begin{equation}
  r_{\min}=\max\{r_{\rm ext},r_{\rm EGUP}\}.
  \label{eq:rmin}
\end{equation}
To compare these two radii, we introduce the dimensionless quantities
\begin{equation}
  X=\omega\rh^2,\qquad A=\frac{\alpha}{\omega},\qquad B=\beta\omega.
  \label{eq:dimensionless}
\end{equation}
Since $\omega r_{\rm ext}^2=1/2$ and
$\omega r_{\rm EGUP}^2=B/(1-AB)$, we distinguish three cases,
\begin{equation}
\begin{aligned}
  {\rm I}   &\quad B<1/(2+A), & r_{\rm EGUP}&<r_{\rm ext},\\
  {\rm II}  &\quad B=1/(2+A), & r_{\rm EGUP}&=r_{\rm ext},\\
  {\rm III} &\quad B>1/(2+A), & r_{\rm EGUP}&>r_{\rm ext}.
\end{aligned}
\label{eq:regimes}
\end{equation}
In cases I and II, the temperature vanishes at $r_{\rm ext}$.
The distinction between them is that in case II the square root in
Eq.~\eqref{eq:factor} also vanishes there. In case III, the two
horizons are still distinct at $r_{\min}$ and the temperature is
finite and positive. The lower bound in this case follows from the
reality of the momentum uncertainty. Whether evaporation stops at
this radius cannot be inferred from Eq.~\eqref{eq:egup} alone.

\section{Thermodynamic properties}
\label{sec:thermo}

\subsection{Temperature}
\label{sec:temperature}

Substituting Eq.~\eqref{eq:T0} into Eq.~\eqref{eq:factor}, we obtain
\begin{equation}
 t(X)\equiv\frac{\TE}{\sqrt{\omega}}
 =\frac{(2X-1)(1+AX)}
 {4\pi\sqrt{X}(1+X)\left[1+z(X)\right]},
 \qquad z(X)=\sqrt{1-AB-\frac{B}{X}}.
 \label{eq:TE}
\end{equation}
We first examine the temperature close to the smallest allowed
horizon radius. In cases I and II, this radius is $r_{\rm ext}$.
Although the temperature vanishes in both cases, its behaviour
in the vicinity of $r_{\rm ext}$ differs.

Let $\delta=X-1/2$ and $k=\sqrt{2}(1+A/2)/(3\pi)$.

\noindent In case I, $z(1/2)>0$, and we find
\begin{equation}
 t(X)=\frac{k}{1+\sqrt{1-(2+A)B}}\,\delta
 +\mathcal O(\delta^2).
 \label{eq:tI}
\end{equation}
In case II, $z(X)=2\sqrt{B\delta/(1+2\delta)}$, so that
\begin{equation}
 t(X)=k\delta-2k\sqrt B\,\delta^{3/2}
 +\mathcal O(\delta^2).
 \label{eq:tII}
\end{equation}
The zero of $2X-1$ in Eq.~\eqref{eq:TE} keeps the slope finite
even when the two lower bounds coincide. The second derivative,
however, diverges as $\delta^{-1/2}$ in case II.

\begin{figure}[!htbp]
 \centering
 \includegraphics[width=\linewidth]{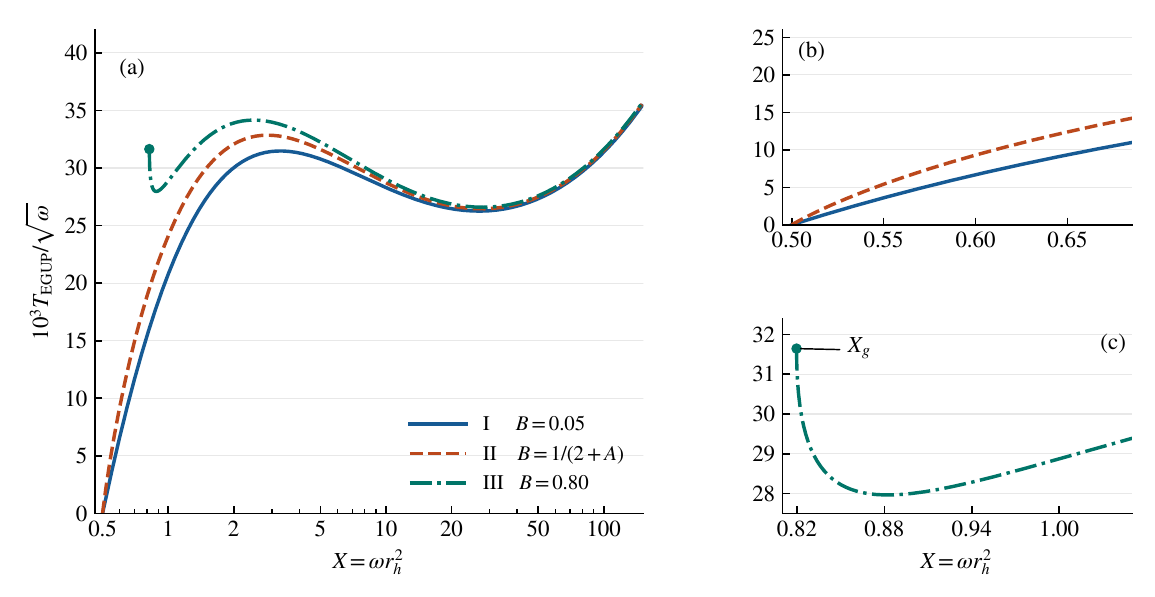}
 \caption{Temperature of the KS black hole for $A=0.03$.
 Panel (a) shows the three cases of Eq.~\eqref{eq:regimes} on
 a logarithmic $X$ axis. Panels (b) and (c) show the neighbourhood
 of the lower bound on a linear scale for cases I and II, and
 case III, respectively. All panels use the same temperature units.
 The dot marks the lower bound in case III.}
 \label{fig:temp}
\end{figure}

In case III, the allowed interval starts at $X_g=B/(1-AB)>1/2$.
Writing $\epsilon=X-X_g$, we obtain
\begin{equation}
 t(X)=t_g\left[1-\frac{\sqrt B}{X_g}\sqrt{\epsilon}
 +\mathcal O(\epsilon)\right],
 \qquad
 t_g=\frac{(2X_g-1)(1+AX_g)}{4\pi\sqrt{X_g}(1+X_g)}.
 \label{eq:tIII}
\end{equation}
Here the temperature decreases as the horizon radius increases
from its lower bound. For instance, for $A=0.03$ and $B=0.8$,
$t$ falls from $0.03164$ at $X_g\simeq0.81967$ to a local minimum
of $0.02796$ at $X\simeq0.88216$, as shown in Fig.~\ref{fig:temp}(c).

For $A>0$, the leading term at large $X$ is
\begin{equation}
 t(X)=\frac{A\sqrt X}{2\pi(1+\sqrt{1-AB})}
 +\mathcal O(X^{-1/2}).
 \label{eq:tlarge}
\end{equation}
Thus, for $A>0$, the temperature in case III must
pass through at least one minimum. For $A=0$, the leading term is instead
$t(X)\sim 1/(4\pi\sqrt X)$, as in the undeformed KS solution.

\subsection{Entropy}
\label{sec:entropy}

Keeping $\omega$, $\alpha$ and $\beta$ fixed, we obtain the entropy
from the first law, $d\SE=dM/\TE$. In terms of
$\mathcal S=\omega\SE$, Eqs.~\eqref{eq:mass} and \eqref{eq:TE} give
\begin{equation}
 \frac{d\mathcal S}{dX}=
 \frac{\pi(1+X)[1+z(X)]}{2X(1+AX)}.
 \label{eq:dS}
\end{equation}
The factor $2X-1$ cancels between $dM/dX$ and $\TE$. Hence the
integrand remains finite at extremality whenever $X=1/2$ belongs
to the allowed interval.

For $A,B>0$, we set $s=\sqrt{1-AB}$ and use
$X=B/(s^2-z^2)$ in Eq.~\eqref{eq:dS}. After integration we find
\begin{equation}
\begin{aligned}
 \frac{\mathcal S(X)-\mathcal S(X_0)}{\pi}
 ={}&\left(1-\frac{B}{2(1+s)}\right)\ln\frac{X}{X_0}
       -(z-z_0)\\
 &+\frac{s}{A}\ln\frac{s+z}{s+z_0}
 +\frac{1-A}{A}\ln\frac{(1+AX)(1+z_0)}
 {(1+AX_0)(1+z)} ,
\end{aligned}
\label{eq:Sexact}
\end{equation}
where $z_0=z(X_0)$. We choose $X_0=1/2$ in cases I and II and
$X_0=X_g$ in case III. This choice leaves the entropy at the lower
bound unspecified.

It is worthwhile to examine the two limiting cases separately.
In the absence of the minimal length, i.e., $B=0$,
Eq.~\eqref{eq:dS} can readily be integrated to give
\begin{equation}
 \frac{\mathcal S_{\rm EUP}(X)-\mathcal S_{\rm EUP}(X_0)}{\pi}
 =\ln\frac{X}{X_0}
 +\frac{1-A}{A}\ln\frac{1+AX}{1+AX_0}.
 \label{eq:SEUP}
\end{equation}
On the other hand, when $A=0$, we have
$z=\sqrt{1-B/X}$, and a straightforward integration yields
\begin{equation}
 \begin{aligned}
 \frac{\mathcal S_{\rm GUP}(X)
 -\mathcal S_{\rm GUP}(X_0)}{\pi}
 ={}&\frac{X(1+z)-X_0(1+z_0)}{2}
 -(z-z_0)\\
 &+\left(1-\frac{B}{4}\right)
 \ln\frac{X}{X_0}+\left(1-\frac{B}{2}\right)
 \ln\frac{1+z}{1+z_0}.
 \end{aligned}
 \label{eq:SGUPexact}
\end{equation}
Here, $z_0=\sqrt{1-B/X_0}$. As expected, in the absence
of both deformations, Eqs.~\eqref{eq:SEUP} and
\eqref{eq:SGUPexact} reduce to
\begin{equation}
 \frac{\mathcal S_0(X)-\mathcal S_0(X_0)}{\pi}
 =X-X_0+\ln\frac{X}{X_0},
\end{equation}
which agrees with Eq.~\eqref{eq:S0}.

\begin{figure}[!htbp]
 \centering
 \includegraphics[width=\linewidth]{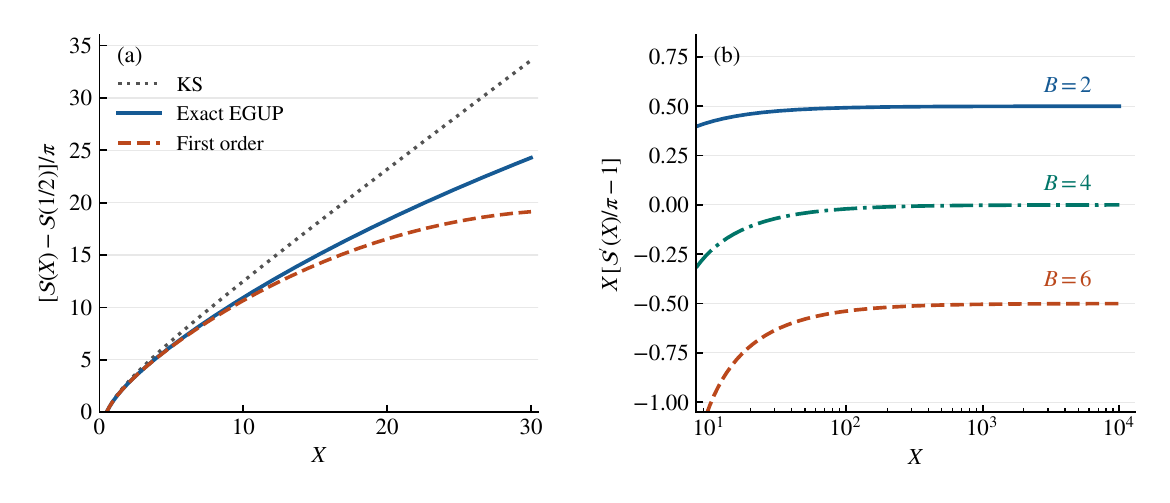}
 \caption{(a) Entropy increase relative to the extremal configuration
 for $A=0.03$ and $B=0.05$. The dotted curve represents the
 undeformed KS solution. (b) For $A=0$, the quantity
 $X(\mathcal S'/\pi-1)$ tends to $1-B/4$ at large $X$.
 The prime denotes differentiation with respect to $X$.}
 \label{fig:entropy}
\end{figure}

For comparison, expanding Eq.~\eqref{eq:dS} to first order in
$AX$ and $B/X$ and integrating over the same interval, we obtain
\begin{equation}
\begin{aligned}
 \frac{\mathcal S^{(1)}(X)-\mathcal S^{(1)}(X_0)}{\pi}
 ={}&(1-A)(X-X_0)-\frac{A}{2}(X^2-X_0^2)\\
 &+\left(1-\frac{B}{4}\right)\ln\frac{X}{X_0}
 +\frac{B}{4}\left(\frac1X-\frac1{X_0}\right).
\end{aligned}
\label{eq:Sfirst}
\end{equation}
This expansion requires $AX\ll1$ and $B/X\ll1$ throughout the
integration interval. In case III, $B/X_g=1-AB$ and
$AX_g=AB/(1-AB)$ cannot both be small. We therefore use
the exact entropy for integrations starting at $X_g$.
For $A=0.03$ and $B=0.05$, the first-order result underestimates
the entropy increase by $2.6\%$ at $X=10$ and by $21.2\%$ at
$X=30$ [Fig.~\ref{fig:entropy}(a)]. The discrepancy grows with
$X$ since $AX$ approaches unity even though $B/X$ decreases.

An interesting feature of Eq.~\eqref{eq:Sfirst} is that the
logarithmic contributions arising from the KS geometry and
the minimal length have opposite signs. Consequently, they
cancel each other when $B=4$, or equivalently,
$\beta=4/\omega$. At this stage, one may ask whether this
result is a consequence of the first-order approximation.

To answer this question, let us reconsider the exact GUP
entropy given in Eq.~\eqref{eq:SGUPexact}. For fixed $B$
and sufficiently large $X$, we obtain
\begin{equation}
 \frac{\mathcal S_{\rm GUP}(X)}{\pi}
 =X+\left(1-\frac{B}{4}\right)\ln X
 +C_S+\mathcal O(X^{-1}),
 \label{eq:Sgup}
\end{equation}
where $C_S$ is an integration constant. Hence, the condition
$\beta=4/\omega$ remains valid beyond the first-order
approximation. In particular, higher-order GUP corrections
do not modify the coefficient of $\ln X$ in the large
horizon radius expansion.

We should point out that, even for $B=4$, the last logarithmic
term in Eq.~\eqref{eq:SGUPexact} survives at finite $X$.
However, its argument approaches a constant as
$X\to\infty$. Therefore, the cancellation concerns the
logarithmic correction to the area law in the large radius
limit. This behaviour is illustrated in
Fig.~\ref{fig:entropy}(b).

The situation is somewhat different in the presence of a
minimal momentum. For $A>0$, the coefficient of
$\ln(X/X_0)$ in Eq.~\eqref{eq:Sexact} vanishes when
$B=2(1+s)$. Solving this equation for $B$, we find
\begin{equation}
 B=4(1-A),\qquad 0<A<\frac{1}{2}.
 \label{eq:Scancel}
\end{equation}
At first sight, Eq.~\eqref{eq:Scancel} may appear to be a
generalization of the condition obtained in the pure GUP
case. However, the remaining logarithmic terms in
Eq.~\eqref{eq:Sexact} also depend on the horizon radius.

In order to examine the asymptotic behaviour of the entropy,
it is more convenient to return to Eq.~\eqref{eq:dS}.
For fixed $A>0$ and $AB<1$, we obtain
\begin{equation}
 \mathcal S(X)
 =\frac{\pi(1+s)}{2A}\ln X+\mathcal O(1),
 \qquad X\to\infty.
 \label{eq:Slarge}
\end{equation}
Since the coefficient of $\ln X$ is strictly positive,
the entropy grows logarithmically even when
Eq.~\eqref{eq:Scancel} is satisfied. Thus, the cancellation
of a particular logarithmic term in the integrated expression
does not imply the disappearance of the logarithmic
dependence of the entropy.

Interestingly, an arbitrarily small but finite minimal
momentum changes the leading behaviour of the entropy at
large horizon radii. This can be understood from the fact
that the perturbative expansion in $AX$ ceases to be valid
when $X$ becomes sufficiently large. Accordingly, the limits
$A\to0$ and $X\to\infty$ cannot be interchanged in the
asymptotic expansion.

\subsection{Heat capacity}
\label{sec:heatcapacity}

At fixed $\omega$, $\alpha$ and $\beta$, the heat capacity reads
\begin{equation}
 \mathcal C(X)\equiv\omega\CE
 =\omega\frac{dM/dX}{d\TE/dX}
 =\frac{2X-1}{8X^{3/2}t'(X)}.
 \label{eq:Cdef}
\end{equation}
Since the mass increases with the outer horizon radius for $X>1/2$,
the sign of $\mathcal C$ is determined by the slope of the
temperature curve. Differentiating Eq.~\eqref{eq:TE} and using
$z'(X)=B/(2X^2z)$, we obtain
\begin{equation}
 \frac{t'}{t}=\frac{2}{2X-1}+\frac{A}{1+AX}
 -\frac{1}{2X}-\frac{1}{1+X}
 -\frac{B}{2X^2z(1+z)}.
\end{equation}
With $B(1+AX)=X(1-z^2)$, Eq.~\eqref{eq:Cdef} reduces to
\begin{equation}
 \mathcal C(X)=
 \frac{\pi z(1+z)(2X-1)(1+X)^2}{\mathcal D(X)},
 \label{eq:CE}
\end{equation}
where
\begin{equation}
 \mathcal D(X)=Xz\left[6+A(2X^2+7X-1)\right]
 -(2X-1)(1+X).
 \label{eq:CD}
\end{equation}
For $A=B=0$, we recover Eq.~\eqref{eq:C0}.

In case II, both the numerator and the denominator of
Eq.~\eqref{eq:CE} vanish at $X=1/2$. To examine this limit,
we use Eqs.~\eqref{eq:tI} and \eqref{eq:tII} in
Eq.~\eqref{eq:Cdef}. For $\delta=X-1/2\to0^+$, we find
\begin{equation}
 \mathcal C(X)=\frac{3\pi}{2+A}
 \begin{cases}
  \big[1+\sqrt{1-(2+A)B}\,\big]\delta+\mathcal O(\delta^2),
   &\text{I},\\[3pt]
  \delta+3\sqrt B\,\delta^{3/2}+\mathcal O(\delta^2),
   &\text{II}.
 \end{cases}
 \label{eq:Cext}
\end{equation}
Thus, in both cases the heat capacity approaches zero from above.
The apparent singularity at the lower bound in case II is removable
and should be excluded when counting the poles of the heat capacity.

In case III, $z(X_g)=0$, whereas $\mathcal D(X_g)\ne0$.
Expanding Eq.~\eqref{eq:CE} about $X_g$, we obtain
\begin{equation}
 \mathcal C(X)=-\frac{\pi(1+X_g)}{1+AX_g}
 \sqrt{\frac{X-X_g}{B}}+\mathcal O(X-X_g).
 \label{eq:Cg}
\end{equation}
The heat capacity again vanishes, but now it approaches zero
from below. Hence, black holes with radii just above the lower
bound are locally unstable.

For fixed $\alpha>0$, the heat capacity approaches a finite
positive value at large horizon radii,
\begin{equation}
 \lim_{\rh\to\infty}\CE=
 \frac{\pi}{\alpha}\left(1+\sqrt{1-\alpha\beta}\right).
 \label{eq:Clarge}
\end{equation}
In this limit, the dependence on the HL parameter $\omega$
disappears, while that on the minimal length parameter $\beta$
persists. For $\alpha=0$, however, $\CE\sim-2\pi\rh^2$, as in
the Schwarzschild case. Thus, an arbitrarily small positive
$\alpha$ is sufficient to ensure the local thermodynamic
stability of sufficiently large black holes.

\begin{figure}[!htbp]
 \centering
 \includegraphics[width=\linewidth]{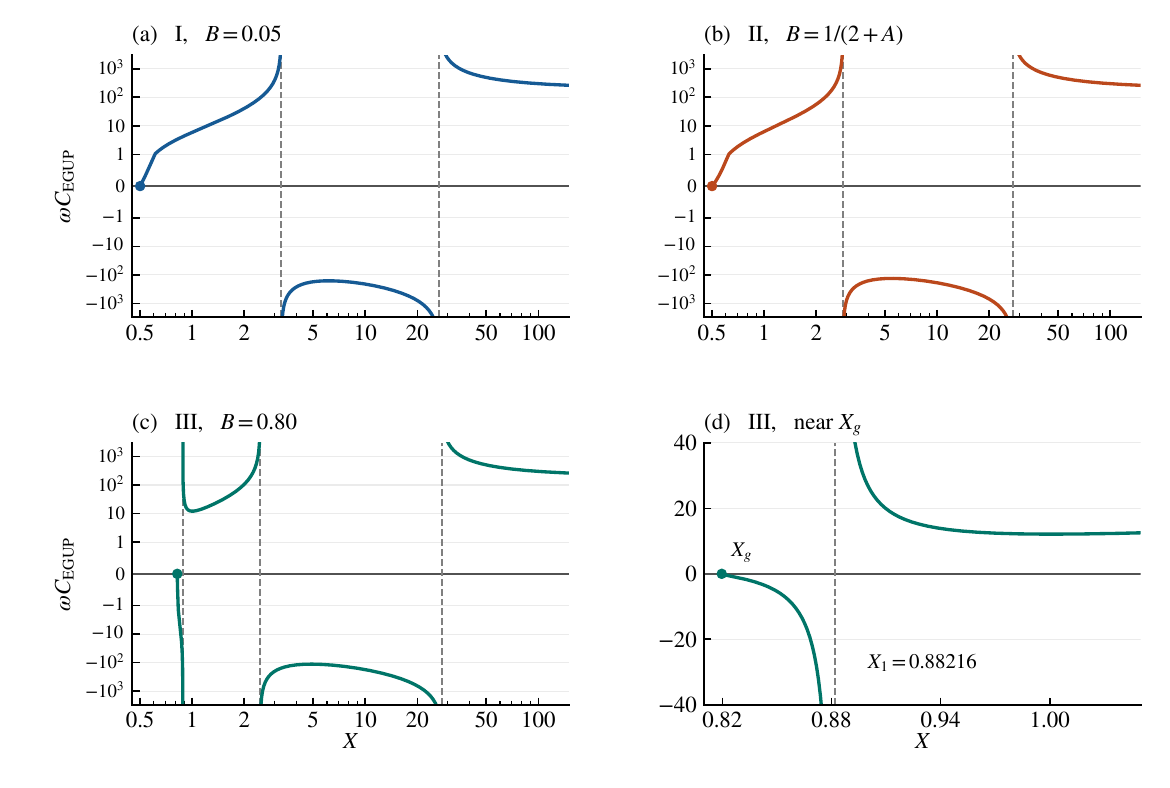}
 \caption{Heat capacity for the same parameters as in
 Fig.~\ref{fig:temp}, with $A=0.03$. In panels (a)--(c), the
 horizontal axis is logarithmic and the vertical axis is linear
 for $|\omega\CE|\leq1$ and logarithmic in magnitude elsewhere.
 The dashed lines indicate the poles. Panel (d) shows the first
 pole in case III on linear scales. The dots mark the limiting
 values at the lower bounds.}
 \label{fig:capacity}
\end{figure}

For the parameters used in Fig.~\ref{fig:capacity}, the heat
capacity changes sign twice in cases I and II and three times
in case III. In the latter case the poles are located at
$X_1\simeq0.88216$, $X_2\simeq2.47026$ and $X_3\simeq27.76055$.
The first pole coincides with the minimum in Fig.~\ref{fig:temp}(c).
The two locally stable branches occupy the intervals
$X_1<X<X_2$ and $X>X_3$. Whether these branches represent
coexisting phases requires a comparison of their free energies.

\section{Davies points and critical behaviour}
\label{sec:critical}

\subsection{Analytical classification of the Davies points}
\label{sec:davies}

The three poles in Fig.~\ref{fig:capacity}(c) raise the question
of whether further poles can occur for other values of $A$ and $B$.
We can answer this question without solving for the horizon radii.
For fixed $A$, we determine the value of $B$ for which the heat
capacity diverges at a given $X$.

We denote by $N$ the number of distinct poles in the open interval
$X>\max\{1/2,B/(1-AB)\}$. In this interval the numerator of
Eq.~\eqref{eq:CE} is positive. Defining $P(X)=2X^2+7X-1$, we
write the condition $\mathcal D(X)=0$ as
\begin{equation}
 z(X)=\frac{(2X-1)(1+X)}{X[6+AP(X)]}.
 \label{eq:Droot}
\end{equation}
Since the right-hand side is positive for $X>1/2$, we can square
Eq.~\eqref{eq:Droot} and solve for $B$ without introducing
spurious roots. We obtain
\begin{equation}
 B_D(X;A)=
 \frac{P(X)[AXP(X)-2X^2+5X+1]}
 {X[6+AP(X)]^2}.
 \label{eq:BD}
\end{equation}
Each intersection of the curve $B_D(X;A)$ with a horizontal
line $B\geq0$ gives a Davies point, provided $X>1/2$.
For $A>0$, the two limiting values are
\begin{equation}
 B_D(1/2;A)=\frac{1}{2+A}\equiv B_g(A),\qquad
 \lim_{X\to\infty}B_D(X;A)=\frac1A.
 \label{eq:BDlimits}
\end{equation}
The first value separates cases I and III. At $B=B_g$ (case II),
the intersection at $X=1/2$ is excluded, as discussed in
Sec.~\ref{sec:heatcapacity}.

Differentiating Eq.~\eqref{eq:BD} at fixed $A$, we find
\begin{equation}
 \frac{\partial B_D}{\partial X}=
 \frac{P^3(X)[A-A_D(X)]}{X^2[6+AP(X)]^3},
 \qquad
 A_D(X)=\frac{6(12X^4+8X^3-39X^2-1)}{P^3(X)}.
 \label{eq:AD}
\end{equation}
The derivative of $A_D$ factorises as
\begin{equation}
 A_D'(X)=-\frac{18(X+1)^2}{P^4(X)}
 (16X^3-44X^2-16X-7).
 \label{eq:ADprime}
\end{equation}
The cubic polynomial has only one positive root,
$X_\dagger\simeq3.115985$. At this radius $A_D$ reaches its
maximum, $A_\dagger\simeq0.091560$. Thus, $B_D$ has at most
two turning points and the heat capacity can have at most
three distinct poles.

For $0<A<A_\dagger$, let $X_a<X_b$ be the two solutions of
$A_D(X)=A$. The curve first rises from $B_g$ to
$B_{\max}=B_D(X_a;A)$, then falls to $B_{\min}=B_D(X_b;A)$
and finally rises towards $1/A$. In particular, $B_{\min}$
may be negative. Counting the intersections on these three
intervals gives the results in Table~\ref{tab:davies}.

\begin{table}[!htbp]
\centering
\caption{Number of distinct Davies points for $0<A<A_\dagger$,
$B\geq0$ and $AB<1$. A double root is counted once.}
\label{tab:davies}
\begin{tabular}{lcc}
\toprule
Case & Condition & $N$\\
\midrule
I and II ($B\leq B_g$)
 & $B<B_{\min}$ & 0\\
 & $B=B_{\min}$ & 1\\
 & $B>B_{\min}$ & 2\\
\midrule
III ($B>B_g$)
 & $B<B_{\min}$ or $B>B_{\max}$ & 1\\
 & $B=B_{\min}$ or $B=B_{\max}$ & 2\\
 & $B_{\min}<B<B_{\max}$ & 3\\
\bottomrule
\end{tabular}
\end{table}

For $A\geq A_\dagger$, $B_D$ is strictly increasing.
Consequently, there are no Davies points in cases I and II
and only one in case III. At $A=A_\dagger$ the derivative
vanishes at $X_\dagger$ without changing sign.

\begin{figure}[!htbp]
 \centering
 \includegraphics[width=\linewidth]{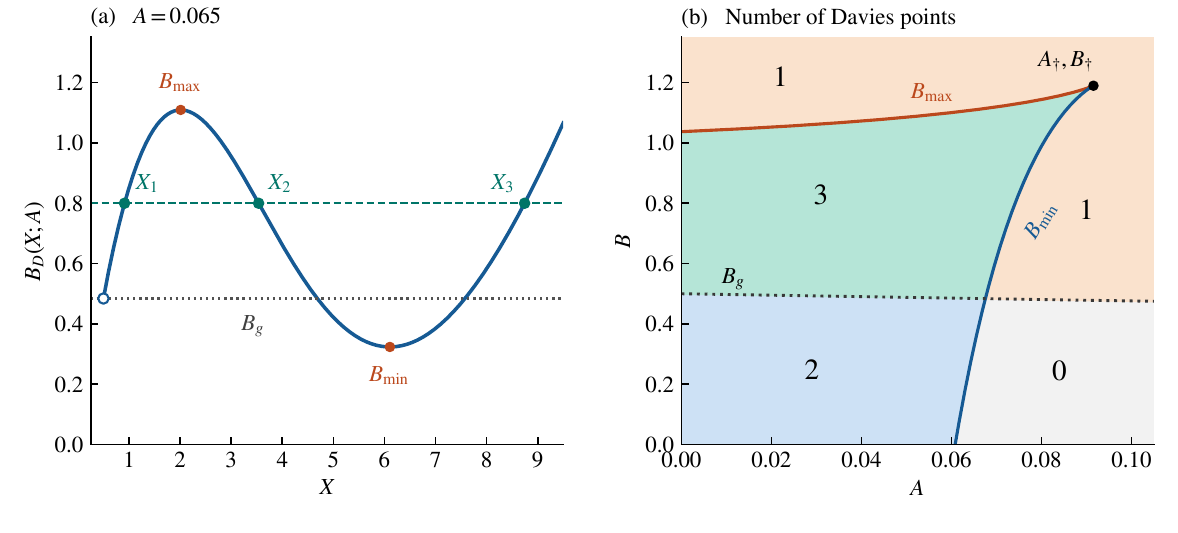}
 \caption{(a) For $A=0.065$, the dashed line $B=0.8$ intersects
 $B_D$ at three radii. The open circle at $X=1/2$ is excluded.
 (b) The numbers indicate the number of distinct poles for $A>0$
 away from the boundary curves. The red and blue curves represent
 $B_{\max}$ and $B_{\min}$, respectively. They meet at
 $(A_\dagger,B_\dagger)$. The dotted line in both panels denotes
 $B_g$.}
 \label{fig:Davies}
\end{figure}

The change in case II occurs when $B_{\min}=B_g$.
Substituting $A=A_D(X_b)$ into this equality gives
$2X_b^2-11X_b-4=0$. Hence
\begin{equation}
 A_\times=A_D\left(\frac{11+\sqrt{153}}{4}\right)
 \simeq0.067539.
 \label{eq:Across}
\end{equation}
Along the dotted line in Fig.~\ref{fig:Davies}(b), two poles
merge at $A_\times$ and disappear for larger $A$.
For comparison, along $B=0$ the merger occurs earlier,
at $A\simeq0.060827$, where $B_{\min}=0$.

For the value $A=0.03$ used in Fig.~\ref{fig:capacity},
$B_{\min}<0$. Three Davies points therefore occur in the
interval $B_g<B<B_{\max}$, with $B_g\simeq0.492611$ and
$B_{\max}\simeq1.061556$. As $B$ increases through $B_g$,
the additional pole enters through the lower end of the
allowed interval.

Finally, for $A=0$, $B_D$ has a single maximum
$B_{\max}\simeq1.037098$ and tends to $-\infty$ at large $X$.
There is one pole for $0\leq B\leq1/2$, two for
$1/2<B<B_{\max}$, one double pole at $B=B_{\max}$ and
none for $B>B_{\max}$.
\subsection{Coalescence of Davies points}
\label{sec:coalescence}

\begin{figure}[!htbp]
 \centering
 \includegraphics[width=\linewidth]{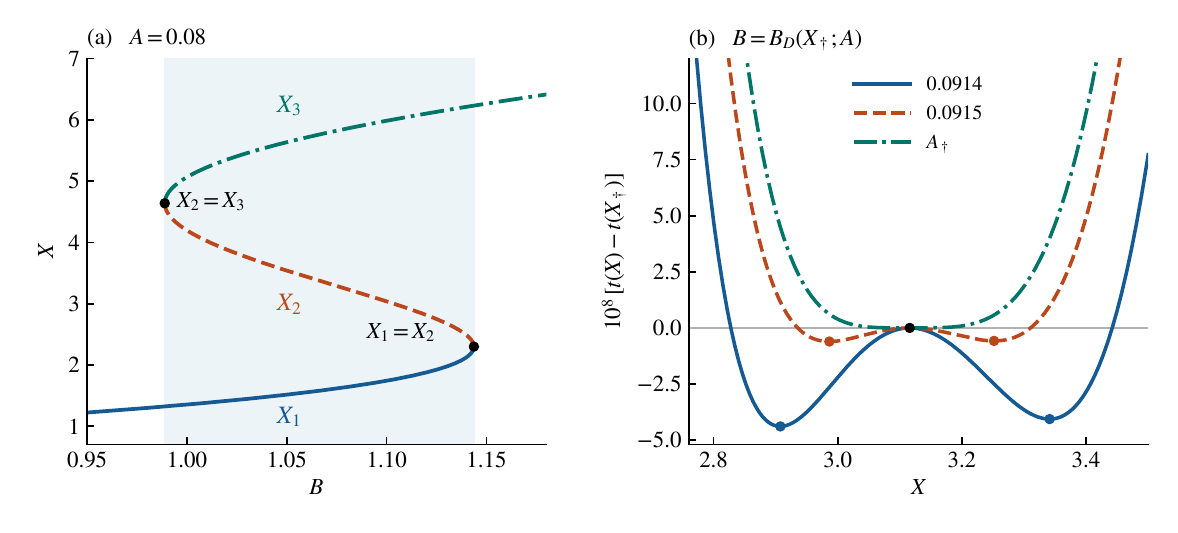}
 \caption{(a) Davies points as functions of $B$ for $A=0.08$.
 The shaded interval contains three distinct poles.
 (b) Temperature profiles along $B=B_D(X_\dagger;A)$.
 The legend gives the values of $A$. For each curve we subtract
 its own value at $X_\dagger$. The coloured dots mark the two
 minima. The black dot is a maximum for $A<A_\dagger$ and a
 quartic minimum at $A=A_\dagger$.}
 \label{fig:coalescence}
\end{figure}

Let $X_1<X_2<X_3$ denote the three Davies points in case III.
As $B$ decreases towards $B_{\min}$, the two larger radii
approach each other, provided $B_{\min}>B_g$. If we increase
$B$ towards $B_{\max}$, it is the two smaller radii that merge.
Figure~\ref{fig:coalescence}(a) illustrates both possibilities
for $A=0.08$.

To examine the temperature at the merger, we write
Eq.~\eqref{eq:CE} in the form
\begin{equation}
 t'(X)=\frac{\mathcal D(X)}
 {8\pi X^{3/2}z(1+z)(1+X)^2}.
 \label{eq:tprimeD}
\end{equation}
The denominator is finite and positive at every interior Davies
point. Moreover, at fixed $X$ and $A$,
\begin{equation}
 \frac{\partial\mathcal D}{\partial B}
 =-\frac{(1+AX)[6+AP(X)]}{2z}<0.
 \label{eq:DB}
\end{equation}
It follows from $\mathcal D(X;A,B_D(X;A))=0$ that a double
zero of $t'$ occurs when $\partial_X B_D=0$ and
$\partial_X^2 B_D\ne0$. Thus, the two branches of the merger
curve admit the parametric representation
\begin{equation}
 A=A_D(X_m),\qquad
 B=B_D(X_m;A_D(X_m)),
 \label{eq:merger}
\end{equation}
where $X_m$ denotes the location of the double root.
Only the part of this curve with $X_m>1/2$, $A\geq0$,
$B\geq0$ and $AB<1$ is admissible.

At either merger, $t'(X_m)=t''(X_m)=0$, and
\begin{equation}
 t(X)-t(X_m)=\frac{t'''(X_m)}{6}(X-X_m)^3
 +\mathcal O\big((X-X_m)^4\big).
 \label{eq:tcubic}
\end{equation}
The temperature has a stationary inflection point. The heat
capacity diverges but retains the same sign on either side.
For $A=0.08$, we find $X_2=X_3\simeq4.63843$ at
$B_{\min}\simeq0.98887$, whereas $X_1=X_2\simeq2.29966$
at $B_{\max}\simeq1.14368$.

The two branches of Eq.~\eqref{eq:merger} meet when
$\partial_X B_D=\partial_X^2 B_D=0$. By Eq.~\eqref{eq:AD},
the second condition reduces to $A_D'(X_\dagger)=0$.
Hence, the three Davies points coincide at the positive root of
\begin{equation}
 16X_\dagger^3-44X_\dagger^2-16X_\dagger-7=0.
 \label{eq:Xdagger}
\end{equation}
Substituting this root into Eqs.~\eqref{eq:AD}, \eqref{eq:BD}
and \eqref{eq:TE}, we obtain
\begin{equation}
\begin{aligned}
 X_\dagger&\simeq3.11598536, & A_\dagger&\simeq0.09155994,\\
 B_\dagger&\simeq1.18948101, & t_\dagger&\simeq0.04297892.
\end{aligned}
\label{eq:dagger}
\end{equation}

Since $A_D''(X_\dagger)<0$, Eq.~\eqref{eq:AD} gives
$\partial_X^3 B_D>0$ at the merger. Together with
Eqs.~\eqref{eq:tprimeD} and \eqref{eq:DB}, this implies
$t'=t''=t'''=0$ and $t^{(4)}>0$ at $X_\dagger$.
At fixed $A_\dagger$ and $B_\dagger$, we find
\begin{equation}
 t(X)-t_\dagger=
 \frac{t^{(4)}(X_\dagger)}{24}(X-X_\dagger)^4
 +\mathcal O\big((X-X_\dagger)^5\big),
 \label{eq:tquartic}
\end{equation}
with $t^{(4)}(X_\dagger)/24\simeq1.91761\times10^{-5}$.
The two minima and the intervening maximum therefore merge
into a single quartic minimum, as shown in
Fig.~\ref{fig:coalescence}(b).

We can also determine how the interval with three poles shrinks
as $A$ approaches $A_\dagger$ from below. Let
$\varepsilon=A_\dagger-A$ and ${K_D}=-A_D''(X_\dagger)/2>0$.
Expanding $A_D(X)=A$ about $X_\dagger$ gives
\begin{equation}
 A_\dagger-{K_D}(X-X_\dagger)^2
 +\mathcal O\big((X-X_\dagger)^3\big)
 =A_\dagger-\varepsilon.
\end{equation}
Consequently, the two solutions are
\begin{equation}
 X_{a,b}=X_\dagger\mp\sqrt{\frac{\varepsilon}{{K_D}}}
 +\mathcal O(\varepsilon).
 \label{eq:Xab}
\end{equation}
Using Eq.~\eqref{eq:AD}, we can write the difference between
the two limiting values of $B$ as
\begin{equation}
 B_{\max}-B_{\min}
 =-\int_{X_a}^{X_b}\frac{\partial B_D}{\partial X}\,dX.
\end{equation}
To leading order, the integration yields
\begin{equation}
 B_{\max}-B_{\min}=
 \frac{4P^3(X_\dagger)}
 {3\sqrt {K_D}\,X_\dagger^2[6+A_\dagger P(X_\dagger)]^3}
 \,\varepsilon^{3/2}+o(\varepsilon^{3/2}).
 \label{eq:width}
\end{equation}
Numerically, we obtain
\begin{equation}
 B_{\max}-B_{\min}\simeq
 97.3365\,(A_\dagger-A)^{3/2}.
\end{equation}
Thus, the separation of the two merger radii decreases as
$\varepsilon^{1/2}$, while the corresponding interval in $B$
shrinks as $\varepsilon^{3/2}$.
\subsection{Scaling of the heat capacity near the Davies points}
\label{sec:exponents}

Let $X_d$ be an interior Davies point and $t_d=t(X_d)$.
We keep $A$ and $B$ fixed and approach $X_d$ by varying the
horizon radius. If $t'(X)$ has a zero of order $n$ at $X_d$,
the first nonvanishing term in the expansion of the temperature is
\begin{equation}
 t(X)-t_d=a_n(X-X_d)^{n+1}
 +\mathcal O\big((X-X_d)^{n+2}\big),
 \qquad a_n=\frac{t^{(n+1)}(X_d)}{(n+1)!}.
 \label{eq:tn}
\end{equation}
Since $X_d>1/2$, the numerator in Eq.~\eqref{eq:Cdef} does
not vanish. Hence,
\begin{equation}
 \mathcal C(X)\sim
 \frac{2X_d-1}{8X_d^{3/2}(n+1)a_n}
 (X-X_d)^{-n}.
 \label{eq:Cpole}
\end{equation}
The heat capacity changes sign at a simple pole and at a triple
pole. At a double pole it diverges with the same sign on both sides.

To express the divergence in terms of temperature, we introduce
the reduced temperature $u=|t-t_d|/t_d$. From
Eq.~\eqref{eq:tn}, we have
\begin{equation}
 |X-X_d|\sim
 \left(\frac{t_d}{|a_n|}\right)^{1/(n+1)}
 u^{1/(n+1)}.
\end{equation}
Substituting this expression into Eq.~\eqref{eq:Cpole},
we obtain
\begin{equation}
 |\mathcal C|\sim K_n u^{-\gamma_C},
 \qquad
 \gamma_C=\frac{n}{n+1},
 \label{eq:gammaC}
\end{equation}
where
\begin{equation}
 K_n=\frac{2X_d-1}
 {8X_d^{3/2}(n+1)|a_n|^{1/(n+1)}t_d^{n/(n+1)}}.
 \label{eq:Kn}
\end{equation}

At a simple Davies point, $t''(X_d)\ne0$ and the leading
contribution to the temperature is quadratic in $X-X_d$.
We therefore recover the exponent $\gamma_C=1/2$.
When two Davies points merge, the cubic term in
Eq.~\eqref{eq:tcubic} gives $\gamma_C=2/3$.
At the merger of all three points, the first nonvanishing
contribution is of fourth order, as seen in
Eq.~\eqref{eq:tquartic}, and the exponent increases to
$\gamma_C=3/4$.

For a numerical check, we evaluate the logarithmic derivative
\begin{equation}
 \gamma_{\rm eff}=-\frac{d\ln|\mathcal C|}{d\ln u}
 =-\frac{t-t_d}{t'}\left[
 \frac{2}{2X-1}-\frac{3}{2X}-\frac{t''}{t'}\right]
 \label{eq:gammaeff}
\end{equation}
on either side of $X_d$. For the simple pole we use the first
minimum in Fig.~\ref{fig:temp}(c), corresponding to $A=0.03$
and $B=0.8$. For the double pole we take $A=0.08$ and
$B=B_{\min}$, where $X_2=X_3$. For the triple pole we use
the parameters of Eq.~\eqref{eq:dagger}. In each case,
the numerical calculations are carried out using the
unrounded values of the parameters and the corresponding
Davies radius.

\begin{figure}[!htbp]
 \centering
 \includegraphics[width=\linewidth]{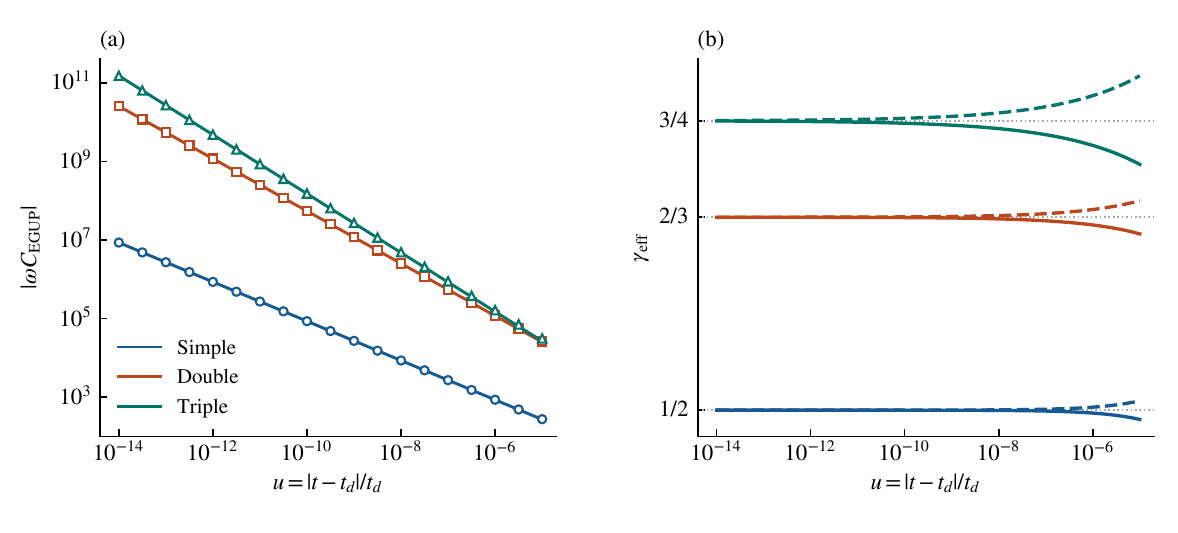}
 \caption{(a) Absolute value of the heat capacity as a function
 of the reduced temperature for $X>X_d$. The symbols are
 obtained from Eq.~\eqref{eq:CE} and the lines from
 Eq.~\eqref{eq:gammaC}, with the amplitudes given by
 Eq.~\eqref{eq:Kn}. (b) Effective exponents for $X>X_d$
 (solid lines) and $X<X_d$ (dashed lines). The dotted lines
 indicate the limiting values $1/2$, $2/3$ and $3/4$.}
 \label{fig:exponents}
\end{figure}

As seen in Fig.~\ref{fig:exponents}(b), the two branches
approach the same limiting exponent from opposite sides.
The convergence is slower at the triple pole. Indeed,
retaining the next term in the expansion of the temperature
gives
\begin{equation}
 \gamma_{\rm eff}=\frac{n}{n+1}
 +\mathcal O\left(u^{1/(n+1)}\right).
\end{equation}
Consequently, the leading corrections to the limiting
exponents are of order $u^{1/2}$, $u^{1/3}$ and $u^{1/4}$
for the simple, double and triple poles, respectively.

The exponents obtained above characterize the local
divergence of the heat capacity near the Davies points
and are determined by the order of the first nonvanishing
derivative of the temperature with respect to the horizon
radius. However, a divergent heat capacity alone is
insufficient to establish the existence of a thermodynamic
phase transition. Whether two locally stable black holes
of different horizon radii can coexist at the same
temperature must be determined by comparing their
Helmholtz free energies.

\subsection{Dependence on the localization scale}
\label{sec:localization}

So far, we have identified the uncertainty in the position
of the emitted particle with the horizon radius. However,
there is a certain degree of arbitrariness in this choice.
For instance, one may equally well consider the diameter
of the black hole as the characteristic length scale.
Therefore, it is worthwhile to examine to what extent
our results depend on this assumption.

Let us consider a more general identification
\begin{equation}
 \Delta x=n r_h,
 \qquad n>0,
 \label{eq:localization}
\end{equation}
where $n$ is a dimensionless constant. Following the same
prescription as in Sec.~\ref{sec:egup} and requiring that the standard
Hawking temperature be recovered in the absence of both
deformations, we obtain
\begin{equation}
 T_{\rm EGUP}^{(n)}
 =T_0\frac{2(1+n^2\alpha r_h^2)}
 {1+\sqrt{1-\alpha\beta
 -\dfrac{\beta}{n^2r_h^2}}}.
 \label{eq:Tn}
\end{equation}
A comparison with the expression obtained for $n=1$
shows that the effect of this choice can be accounted
for by the following redefinition of the deformation
parameters,
\begin{equation}
 \widetilde A=n^2 A,
 \qquad
 \widetilde B=\frac{B}{n^2}.
 \label{eq:rescaling}
\end{equation}
Interestingly, their product remains unchanged,
\begin{equation}
 \widetilde A\widetilde B=AB.
\end{equation}
Consequently, all the thermodynamic quantities derived
above can be obtained for an arbitrary value of $n$
by making the replacements given in
Eq.~\eqref{eq:rescaling}, provided that the same entropy
normalization is adopted at the corresponding lower bound.

In particular, the lower bound imposed by the EGUP
now reads
\begin{equation}
 X_g^{(n)}=\frac{B}{n^2(1-AB)},
\end{equation}
and the condition $X_g^{(n)}=1/2$ yields
\begin{equation}
 B_g^{(n)}=\frac{n^2}{2+n^2 A}.
 \label{eq:Bgn}
\end{equation}
Similarly, denoting the coordinates of the point at which
the three Davies points coalesce for $n=1$ by
$(A_\dagger,B_\dagger)$, we find
\begin{equation}
 A_\dagger^{(n)}=\frac{A_\dagger}{n^2},
 \qquad
 B_\dagger^{(n)}=n^2 B_\dagger.
 \label{eq:triple_n}
\end{equation}
For instance, for $n=2$, we obtain
\begin{equation}
 A_\dagger^{(2)}\simeq 0.022890,
 \qquad
 B_\dagger^{(2)}\simeq 4.757924.
\end{equation}
The corresponding horizon radius and temperature remain
unchanged.

It follows that the numerical values of the deformation
parameters at which the Davies points coalesce depend on
the choice of the localization scale. For a given pair
$(A,B)$, even the number of Davies points may change
with $n$. Nevertheless, the three regimes discussed above,
the possible multiplicities of the Davies points and the
associated scaling exponents are preserved under the
transformation given in Eq.~\eqref{eq:rescaling}.

\section{Phase structure}
\label{sec:phase}

\subsection{Helmholtz free energy and phase coexistence}
\label{sec:coexistence}

In the previous section, we have seen that, depending on
the values of the deformation parameters, the heat capacity
may be positive in two disjoint intervals of the horizon
radius. In such a case, a small and a large black hole
can be in thermal equilibrium at the same temperature.
In order to determine which of these configurations is
thermodynamically preferred, we examine their Helmholtz
free energies at fixed $\omega$, $\alpha$ and $\beta$.
Throughout this section, we restrict our comparison to
the black hole configurations.

Let us denote the temperature of the heat bath by $T$
and introduce the dimensionless quantity
$\tau=T/\sqrt{\omega}$. Accordingly, we write the
Helmholtz free energy in the following dimensionless form,
\begin{equation}
 f(X;\tau)\equiv\sqrt{\omega}\,(M-T\SE)
 =m(X)-\tau\mathcal S(X),
 \qquad
 m(X)=\sqrt{\omega}M=\frac{2X+1}{4\sqrt X}.
 \label{eq:free}
\end{equation}
Here, we treat $X$ and $\tau$ as independent variables. Note that for $A>0$, Eqs.~\eqref{eq:Slarge} and \eqref{eq:free} imply
that $f(X;\tau)\to+\infty$ as $X\to\infty$ at
any fixed finite bath temperature. Hence, the free
energy is bounded from below within the family of
black hole configurations considered here, even
in the absence of a cavity.

Making use of the first law of thermodynamics,
$m'(X)=t(X)\mathcal S'(X)$, we obtain
\begin{equation}
 \frac{\partial f}{\partial X}
 =[t(X)-\tau]\mathcal S'(X),
 \qquad
 \left.\frac{\partial^2 f}{\partial X^2}
 \right|_{t(X)=\tau}
 =t'(X)\mathcal S'(X).
 \label{eq:fstationary}
\end{equation}
Since $\mathcal S'(X)>0$, as can be seen from
Eq.~\eqref{eq:dS}, the stationary points of the free
energy in the interior of the physical domain satisfy
$t(X)=\tau$. Moreover, a positive slope of the temperature
curve corresponds to a local minimum of the free energy,
whereas a negative slope gives rise to a local maximum.

We first consider cases I and II for $A>0$, assuming
that there exist two simple Davies points, $X_1<X_2$.
In both cases, the temperature vanishes at $X=1/2$,
increases up to a local maximum at $X_1$ and then
decreases until it reaches a local minimum at $X_2$.
Beyond this point, it increases indefinitely.
Consequently, the small and large black holes are
locally stable in the intervals $1/2<X<X_1$ and
$X>X_2$, respectively.

In case III, the situation is slightly different.
When three simple Davies points, $X_1<X_2<X_3$,
are present, the temperature has two local minima
separated by a local maximum. In this case, the two
locally stable branches are located in the intervals
$X_1<X<X_2$ and $X>X_3$.

For convenience, we denote the temperatures at the
Davies points by $t_i=t(X_i)$. Then, the common
temperature interval of the two locally stable
branches can be expressed as
\begin{equation}
 \tau_-<\tau<\tau_+,
 \qquad
 (\tau_-,\tau_+)=
 \begin{cases}
 (t_2,t_1), & \text{cases I and II},\\[2mm]
 (\max\{t_1,t_3\},t_2), & \text{case III}.
 \end{cases}
 \label{eq:overlap}
\end{equation}
In what follows, we denote the corresponding solutions
of $t(X)=\tau$ by $X_s$ and $X_\ell$, where
$X_s<X_\ell$.

At the transition temperature, $\tau_{\rm tr}$, the
two black holes have the same Helmholtz free energy.
Thus, from Eq.~\eqref{eq:free}, we obtain
\begin{equation}
 t(X_s)=t(X_\ell)=\tau_{\rm tr}
 =\frac{m(X_\ell)-m(X_s)}
 {\mathcal S(X_\ell)-\mathcal S(X_s)}.
 \label{eq:coexist}
\end{equation}
It is worth mentioning that the integration constant
in the entropy does not enter Eq.~\eqref{eq:coexist}.

Alternatively, we can make use of
Eq.~\eqref{eq:fstationary} and express the difference
between the free energies of the two configurations as
\begin{equation}
 \begin{aligned}
 \Delta f(\tau)
 &\equiv f(X_\ell;\tau)-f(X_s;\tau)\\
 &=\int_{X_s}^{X_\ell}
 [t(X)-\tau]\mathcal S'(X)\,dX.
 \end{aligned}
 \label{eq:dfarea}
\end{equation}
At the transition temperature, the integral in
Eq.~\eqref{eq:dfarea} vanishes. This is precisely
Maxwell's equal area construction in the
temperature--entropy plane.

Before proceeding with the numerical calculations,
let us examine whether Eq.~\eqref{eq:coexist}
necessarily admits a solution. Since the integrand in
Eq.~\eqref{eq:dfarea} vanishes at both integration
limits, differentiation with respect to $\tau$ yields
\begin{equation}
 \frac{d\Delta f}{d\tau}
 =-\big[\mathcal S(X_\ell)-\mathcal S(X_s)\big]<0.
 \label{eq:dfslope}
\end{equation}
Therefore, the free energy difference is a strictly
decreasing function of the temperature. An immediate
consequence of this result is that the two free
energy branches can intersect at most once.

Let us now return to cases I and II. As $\tau$
approaches $t_2$ from above, $X_\ell$ approaches
$X_2$. In this limit, $t(X)\geq t_2$ throughout the
integration interval in Eq.~\eqref{eq:dfarea}.
On the other hand, as $\tau$ approaches $t_1$ from
below, $X_s$ approaches $X_1$ and $t(X)\leq t_1$
between the two integration limits. Consequently,
\begin{equation}
 \Delta f(t_2^+)>0,
 \qquad
 \Delta f(t_1^-)<0.
 \label{eq:crossIandII}
\end{equation}
Together with Eq.~\eqref{eq:dfslope}, these inequalities
guarantee the existence of a unique transition
temperature in the interval $t_2<\tau_{\rm tr}<t_1$.
Below this temperature, the small black hole has
the lower free energy, while above it the large
black hole is thermodynamically preferred.
Since the entropies of the two configurations are
different at $\tau_{\rm tr}$, the transition is of
first order.

Interestingly, the same conclusion cannot be drawn
solely from the existence of three Davies points
in case III. At the upper bound of the common
temperature interval, $X_s$ approaches $X_2$ and
$t(X)\leq t_2$ between $X_2$ and $X_\ell$.
Hence, $\Delta f(\tau_+^-)<0$, as in the previous
two cases. However, the sign of the free energy
difference at the lower bound depends on the
relative magnitudes of $t_1$ and $t_3$.
Accordingly, a necessary and sufficient condition
for the two branches to intersect within the
common temperature interval is
\begin{equation}
 \Delta f(\tau_-^+)>0.
 \label{eq:crosscriterion}
\end{equation}

For $t_3\geq t_1$, $X_\ell$ approaches $X_3$ as
$\tau\to\tau_-^+$, and $t(X)\geq t_3$ throughout
the integration interval. Thus,
Eq.~\eqref{eq:crosscriterion} is automatically
satisfied. For $t_1>t_3$, however, the integrand
in Eq.~\eqref{eq:dfarea} changes sign, and one
has to evaluate the integral to determine whether
the two black holes can coexist.

\begin{figure}[!htbp]
 \centering
 \includegraphics[width=\linewidth]{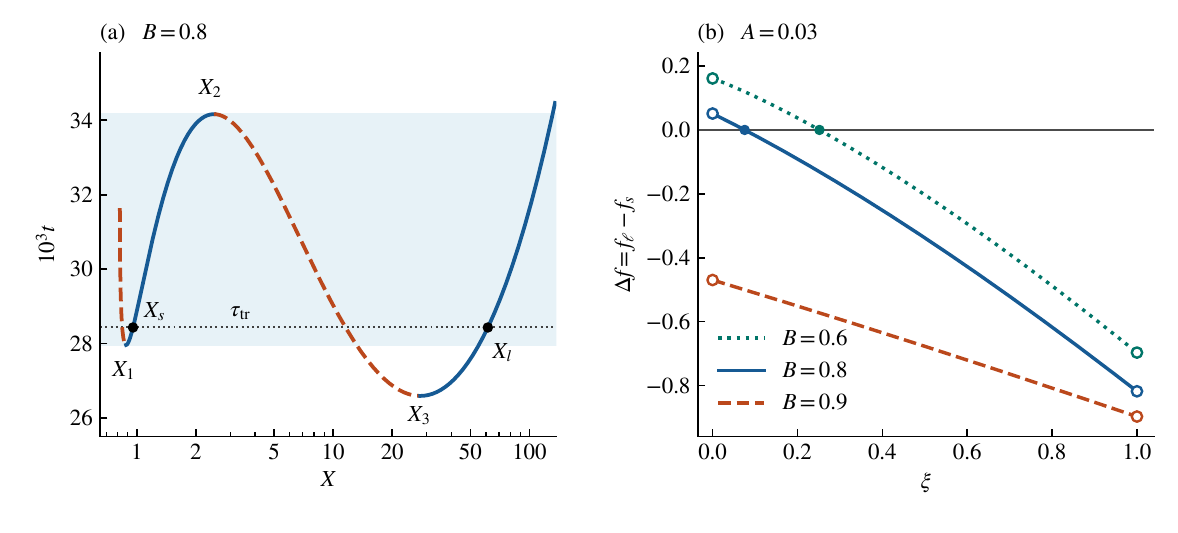}
 \caption{(a) Temperature as a function of $X$ in
 case III on a logarithmic horizontal scale. The solid
 and dashed curves correspond to positive and negative
 heat capacities, respectively. The shaded band indicates
 the common temperature interval of the two locally
 stable branches. The black dots denote the coexisting
 black holes. (b) Free energy difference as a function
 of $\xi=(\tau-\tau_-)/(\tau_+-\tau_-)$, where the
 limiting temperatures are evaluated separately for
 each value of $B$. Open circles denote the limiting
 values of the free energy difference, while filled
 circles indicate the transition temperatures.}
 \label{fig:coexistence}
\end{figure}

To illustrate this point, we consider $A=0.03$ and
$B=0.8$. For these values of the deformation parameters,
the two locally stable branches have a common
temperature interval of $0.027964<\tau<0.034164$.
Solving Eq.~\eqref{eq:coexist} numerically, we find
\begin{equation}
 \tau_{\rm tr}\simeq0.02843264,\qquad
 X_s\simeq0.95629,\qquad X_\ell\simeq61.38085.
 \label{eq:coexexample}
\end{equation}
The corresponding configurations are indicated by
the black dots in Fig.~\ref{fig:coexistence}(a).

As can be seen from Fig.~\ref{fig:coexistence}(b),
for $B=0.6$, the two free energies become equal at
$\tau_{\rm tr}\simeq0.02820547$. For $B=0.9$, however,
the large black hole has a lower free energy throughout
the common temperature interval. Keeping $A=0.03$
fixed, we find that the limiting condition
$\Delta f(\tau_-^+)=0$ is reached at $B\simeq0.810014$,
where $X_s$ coincides with the first Davies point.

We should emphasize that the above comparison concerns
the two locally stable branches in the interior of the
physical domain. In case III, the lower bound $X_g$
occurs at a finite temperature. The possible role of
this boundary configuration in determining the global
minimum of the free energy requires a separate
consideration.

\subsection{First-order phase transitions in cases I and II}
\label{sec:doubletransition}

Having established the existence of a first-order phase
transition in cases I and II, we now investigate how the
difference between the two coexisting black holes disappears
as the two Davies points approach each other. In particular,
we are interested in the behaviour of the horizon radii,
the entropy difference and the latent heat in the vicinity
of the coalescence point.

Let us denote the coordinates of this point by
$(X_c,A_c,B_c)$ and the corresponding temperature by
$t_c=t(X_c;A_c,B_c)$. At this point, we have
\begin{equation}
 \left.\frac{\partial t}{\partial X}\right|_c
 =\left.\frac{\partial^2 t}{\partial X^2}\right|_c=0,
 \qquad
 \left.\frac{\partial^3 t}{\partial X^3}\right|_c>0.
 \label{eq:doubleconditions}
\end{equation}
In case I, we keep $B$ fixed and increase $A$ towards
its critical value. In case II, on the other hand, the
two deformation parameters are related through
$B=1/(2+A)$. Therefore, in order to remain in case II,
we have to vary both parameters simultaneously.

For convenience, we introduce
\begin{equation}
 \epsilon=A_c-A,\qquad x=X-X_c,
 \label{eq:doubleepsilon}
\end{equation}
where $\epsilon>0$. Along either of the above paths,
we shall write $t(X;\epsilon)$ for the temperature.
Expanding it around the coalescence point and making
use of Eq.~\eqref{eq:doubleconditions}, we obtain
\begin{equation}
 \begin{aligned}
 t(X;\epsilon)
 ={}&t(X_c;\epsilon)-k\epsilon x+cx^3+\mathcal O(\epsilon^2|x|,\epsilon x^2,x^4),
 \end{aligned}
 \label{eq:doubleexpansion}
\end{equation}
where
\begin{equation}
 k=-\left.\frac{\partial^2t}
 {\partial\epsilon\,\partial X}\right|_c,
 \qquad
 c=\frac{1}{6}\left.
 \frac{\partial^3t}{\partial X^3}\right|_c.
 \label{eq:doublekc}
\end{equation}
Here, the derivative with respect to $\epsilon$ is
taken along the path under consideration. More explicitly,
we have
\begin{equation}
 k=
 \begin{cases}
 \displaystyle
 \left.\frac{\partial^2t}
 {\partial A\,\partial X}\right|_c,
 & \text{case I},\\[4mm]
 \displaystyle
 \left.\left(
 \frac{\partial^2t}{\partial A\,\partial X}
 -\frac{1}{(2+A)^2}
 \frac{\partial^2t}{\partial B\,\partial X}
 \right)\right|_c,
 & \text{case II}.
 \end{cases}
 \label{eq:doublekpaths}
\end{equation}

It follows from Eq.~\eqref{eq:doubleexpansion} that,
for $k>0$, the locations of the two Davies points
are given by
\begin{equation}
 X_{1,2}=X_c\mp\sqrt{\frac{k}{3c}}\,
 \epsilon^{1/2}+\mathcal O(\epsilon).
 \label{eq:doubleDavies}
\end{equation}
However, the horizon radii of the coexisting black holes
have to be determined from the equality of their
temperatures and free energies.

To this end, let us introduce the scaled variable $y$
and the scaled transition temperature $\eta$ as follows,
\begin{equation}
 x=\sqrt{\frac{k}{c}}\,\epsilon^{1/2}y,
 \qquad
 \eta=\frac{\sqrt{c}}{k^{3/2}\epsilon^{3/2}}
 \big[\tau_{\rm tr}-t(X_c;\epsilon)\big].
 \label{eq:doublescaled}
\end{equation}
Then, to the lowest order in $\epsilon$, the equal
temperature condition reduces to
\begin{equation}
 y_s^3-y_s=y_\ell^3-y_\ell=\eta.
 \label{eq:doubleequalT}
\end{equation}
Furthermore, since $\mathcal S'(X_c)$ is finite and
positive, Maxwell's equal area condition,
Eq.~\eqref{eq:dfarea}, takes the form
\begin{equation}
 \int_{y_s}^{y_\ell}
 (y^3-y-\eta)\,dy=0.
 \label{eq:doubleMaxwell}
\end{equation}
The simultaneous solution of
Eqs.~\eqref{eq:doubleequalT} and
\eqref{eq:doubleMaxwell} for the two locally stable
branches yields
\begin{equation}
 y_s=-1,\qquad y_\ell=1,\qquad \eta=0.
 \label{eq:doublesolution}
\end{equation}
Consequently, the transition temperature and the
locations of the coexisting black holes are given by
\begin{align}
 \tau_{\rm tr}
 &=t(X_c;\epsilon)+\mathcal O(\epsilon^2),
 \label{eq:doubleTtr}\\
 X_s&=X_c-\sqrt{\frac{k}{c}}\,
 \epsilon^{1/2}+\mathcal O(\epsilon),
 \label{eq:doubleXs}\\
 X_\ell&=X_c+\sqrt{\frac{k}{c}}\,
 \epsilon^{1/2}+\mathcal O(\epsilon).
 \label{eq:doubleXl}
\end{align}
A comparison with Eq.~\eqref{eq:doubleDavies} reveals
that
\begin{equation}
 \lim_{\epsilon\to0^+}
 \frac{X_\ell-X_s}{X_2-X_1}=\sqrt{3}.
 \label{eq:doubleratio}
\end{equation}
Interestingly, this ratio is independent of the
deformation parameters and remains the same in
both cases.

We can now examine the behaviour of the thermodynamic
quantities of interest. Recalling that $X=\omega r_h^2$,
we obtain the difference between the horizon radii of
the large and small black holes as
\begin{equation}
 \sqrt{\omega}\,\Delta r_h
 =\sqrt{\frac{k}{cX_c}}\,
 \epsilon^{1/2}+\mathcal O(\epsilon),
 \label{eq:doubleradius}
\end{equation}
where $\Delta r_h=r_{h,\ell}-r_{h,s}$.
Similarly, expanding the entropy around $X_c$, we find
\begin{equation}
 \omega\Delta S
 =2\mathcal S'_c\sqrt{\frac{k}{c}}\,
 \epsilon^{1/2}+\mathcal O(\epsilon),
 \label{eq:doubleentropy}
\end{equation}
where $\Delta S=S_\ell-S_s$ and
$\mathcal S'_c=\mathcal S'(X_c;A_c,B_c)$.

The latent heat associated with the transition from
the small to the large black hole is given by
$L=T_{\rm tr}\Delta S$. Thus, we obtain
\begin{equation}
 \sqrt{\omega}\,L
 =2t_c\mathcal S'_c\sqrt{\frac{k}{c}}\,
 \epsilon^{1/2}+\mathcal O(\epsilon).
 \label{eq:doublelatent}
\end{equation}
Hence, all three quantities vanish with the same
exponent as the two Davies points coalesce,
\begin{equation}
 \Delta r_h\sim\epsilon^{1/2},
 \qquad
 \Delta S\sim\epsilon^{1/2},
 \qquad
 L\sim\epsilon^{1/2}.
 \label{eq:doubleexponents}
\end{equation}

In order to verify our analytical findings, we first
consider case I and set $B=0.05$. Solving
Eq.~\eqref{eq:doubleconditions} numerically, we obtain
\begin{equation}
 A_c\simeq0.06140520,\qquad
 X_c\simeq6.49979671,\qquad
 t_c\simeq0.03503128.
 \label{eq:doublecaseI}
\end{equation}
For these values, we find
$k\simeq0.01789516$ and
$c\simeq5.861131\times10^{-6}$.
Substituting them into Eqs.~\eqref{eq:doubleradius}--%
\eqref{eq:doublelatent}, we obtain
\begin{equation}
 \begin{aligned}
 \sqrt{\omega}\,\Delta r_h
 &\simeq21.673408\,\epsilon^{1/2},\\
 \omega\Delta S
 &\simeq285.547269\,\epsilon^{1/2},\\
 \sqrt{\omega}\,L
 &\simeq10.003085\,\epsilon^{1/2}.
 \end{aligned}
 \label{eq:doubleamplitudesI}
\end{equation}

In case II, the coalescence point lies on the curve
$B=1/(2+A)$. In this case, we find
\begin{equation}
 \begin{aligned}
 A_c&\simeq0.06753854,\qquad
 B_c\simeq0.48366692,\\
 X_c&\simeq5.84232922,\qquad
 t_c\simeq0.03694737.
 \end{aligned}
 \label{eq:doublecaseII}
\end{equation}
Using the second expression in
Eq.~\eqref{eq:doublekpaths}, we obtain
$k\simeq0.01901532$ and
$c\simeq8.345199\times10^{-6}$.
Accordingly,
\begin{equation}
 \begin{aligned}
 \sqrt{\omega}\,\Delta r_h
 &\simeq19.748788\,\epsilon^{1/2},\\
 \omega\Delta S
 &\simeq244.383331\,\epsilon^{1/2},\\
 \sqrt{\omega}\,L
 &\simeq9.029321\,\epsilon^{1/2}.
 \end{aligned}
 \label{eq:doubleamplitudesII}
\end{equation}

\begin{figure}[!htbp]
 \centering
 \includegraphics[width=\linewidth]{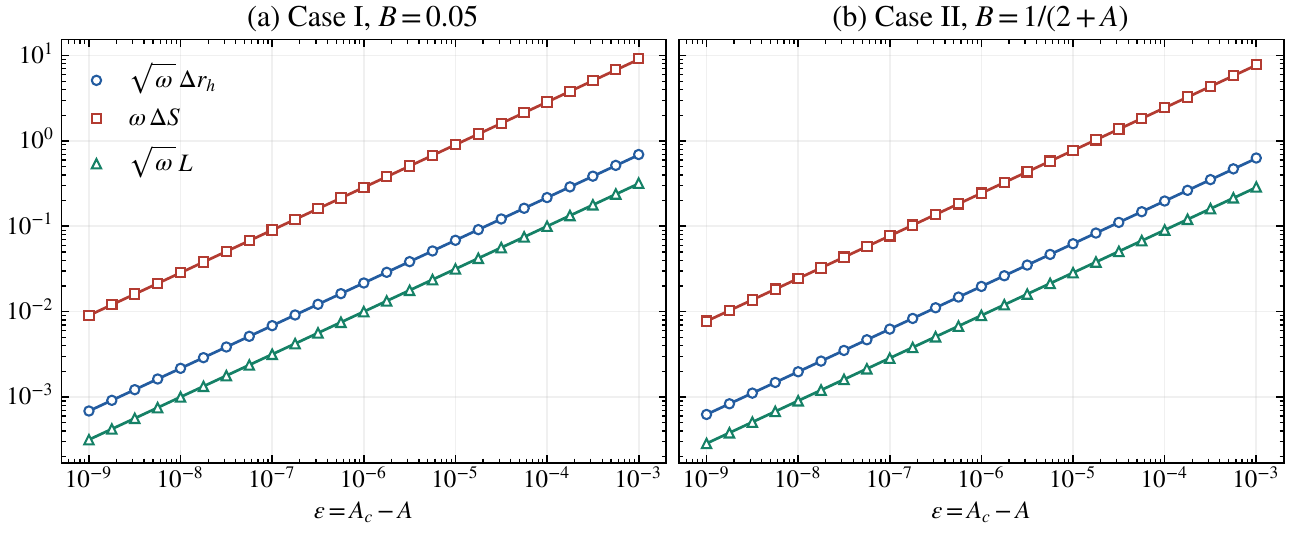}
 \caption{Differences between the horizon radii and
 entropies of the coexisting black holes, together with
 the latent heat, as functions of $\epsilon=A_c-A$
 on logarithmic scales. (a) Case I with $B=0.05$.
 (b) Case II with $B=1/(2+A)$. The symbols are obtained
 by solving Eq.~\eqref{eq:coexist} numerically, whereas
 the solid lines represent the analytical expressions
 given in Eqs.~\eqref{eq:doubleamplitudesI} and
 \eqref{eq:doubleamplitudesII}, respectively.}
 \label{fig:double_scaling}
\end{figure}

In Fig.~\ref{fig:double_scaling}, we compare the above
expressions with the numerical solutions of the full
coexistence equations. In both cases, we have used
25 logarithmically spaced values of $\epsilon$ ranging
from $10^{-9}$ to $10^{-3}$. As can be seen from
the figure, the numerical results agree very well
with the analytical predictions.

As a further check, we have also determined the
exponents independently by fitting the numerical
results in the interval
$10^{-9}\leq\epsilon\leq10^{-6}$ to a power law.
For $\Delta r_h$, $\Delta S$ and $L$, respectively,
we obtain $0.50000116$, $0.50000170$ and $0.50000123$
in case I, and $0.50000104$, $0.50000156$ and
$0.50000111$ in case II. These results confirm
the exponent $1/2$ obtained in Eq.~\eqref{eq:doubleexponents}.

Finally, it is instructive to examine the free energy
at the coalescence point itself. Setting $\tau=t_c$
and making use of Eqs.~\eqref{eq:fstationary} and
\eqref{eq:doubleconditions}, we find
\begin{equation}
 f(X;t_c)-f(X_c;t_c)
 =\frac{c\mathcal S'_c}{4}(X-X_c)^4
 +\mathcal O\big((X-X_c)^5\big).
 \label{eq:doublefreecritical}
\end{equation}
Since both $c$ and $\mathcal S'_c$ are positive,
the free energy has a local minimum at $X_c$,
although its second derivative vanishes there.
Thus, the two locally stable black hole configurations
merge into a single locally stable configuration
at the termination of the first-order phase transition
line.

\subsection{Swallowtail structure and latent heat in case III}
\label{sec:swallowtail}

Let us now turn our attention to case III. As discussed in
Sec.~\ref{sec:coexistence}, the existence of three Davies
points does not necessarily imply that a first-order phase
transition takes place. We shall first consider the set of
parameters $A=0.03$ and $B=0.8$, for which the coexistence
condition is satisfied.

\begin{figure}[!htbp]
 \centering
 \includegraphics[width=\linewidth]{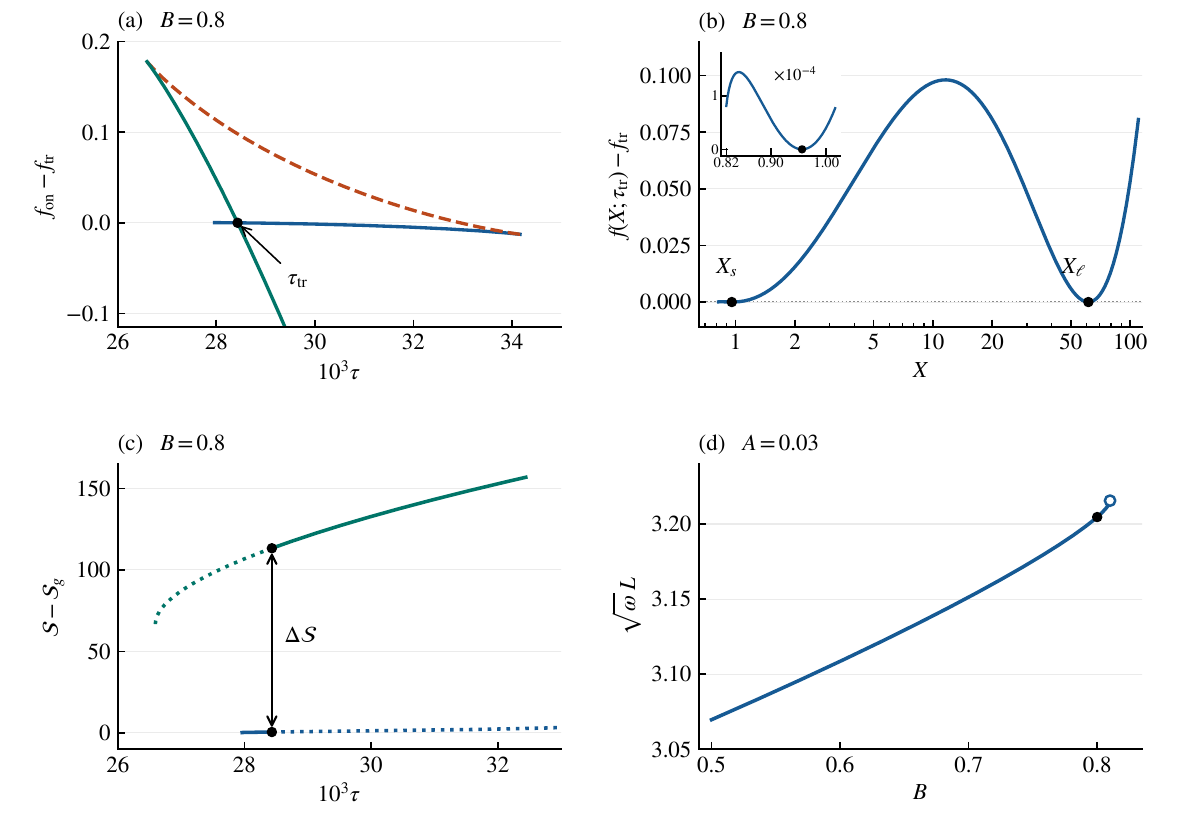}
 \caption{First-order phase transition in case III
 for $A=0.03$. In panels (a)--(c), $B=0.8$.
 (a) Swallowtail structure of the Helmholtz free
 energy. The solid curves correspond to the locally
 stable branches, while the dashed curve denotes
 the intermediate unstable branch. Only $X\geq X_1$
 is shown. (b) Helmholtz free energy as a function
 of $X$ at the transition temperature. The inset
 shows the behaviour near $X_g$. In both panels,
 $f_{\rm tr}$ denotes the common free energy of the
 two coexisting black holes. (c) Entropy discontinuity
 at the transition temperature. The dotted curves
 indicate the continuations of the branches with
 higher free energy. (d) Variation of the latent
 heat with $B$ along the coexistence curve. The
 filled dot corresponds to $B=0.8$, while the open
 circle denotes the limiting configuration
 $X_s\to X_1$.}
 \label{fig:swallowtail}
\end{figure}

In Fig.~\ref{fig:swallowtail}(a), we plot the Helmholtz
free energy as a function of the temperature by using
$X$ as a parameter,
\begin{equation}
 \tau=t(X),\qquad
 f_{\rm on}(X)=m(X)-t(X)\mathcal S(X).
 \label{eq:fon}
\end{equation}
For the sake of convenience, we set $\mathcal S(X_g)=0$
in the numerical calculations. The small and large black
hole branches intersect at the temperature given in
Eq.~\eqref{eq:coexexample} and, together with the
intermediate unstable branch, form the characteristic
swallowtail structure.

It is also instructive to examine the Helmholtz free
energy as a function of $X$ at the transition temperature.
As can be seen from Fig.~\ref{fig:swallowtail}(b), the
two local minima have the same depth and are separated
by a local maximum at $X\simeq11.57081$. The behaviour
of the free energy in the vicinity of the lower bound
$X_g$ is shown separately in the inset.

Making use of the first law of thermodynamics in
Eq.~\eqref{eq:fon}, we obtain
\begin{equation}
 \frac{df_{\rm on}}{dX}
 =-\mathcal S(X)t'(X),
 \qquad
 \frac{df_{\rm on}}{d\tau}
 =-\mathcal S(X).
 \label{eq:fslope}
\end{equation}
Since the entropy is an increasing function of the
horizon radius, the slope of the large black hole
branch is more negative than that of the small black
hole branch at the intersection. Consequently, the
Helmholtz free energy remains continuous at the
transition temperature, whereas its first derivative
undergoes a finite discontinuity. The corresponding
jump in the entropy is illustrated in
Fig.~\ref{fig:swallowtail}(c).

An interesting consequence of Eq.~\eqref{eq:coexist}
is that the latent heat can be expressed entirely
in terms of the horizon radii of the coexisting
black holes. Indeed, we have
\begin{equation}
 \begin{aligned}
 \sqrt{\omega}\,L
 &=\tau_{\rm tr}
 \big[\mathcal S(X_\ell)-\mathcal S(X_s)\big]\\
 &=m(X_\ell)-m(X_s)\\
 &=\frac{\sqrt{X_\ell}-\sqrt{X_s}}{2}
 \left(1-\frac{1}{2\sqrt{X_sX_\ell}}\right).
 \end{aligned}
 \label{eq:latent}
\end{equation}
Although the deformation parameters do not appear
explicitly in the last expression, their effects are
incorporated through $X_s$ and $X_\ell$. Moreover,
since $X_\ell>X_s>1/2$, the latent heat is positive.

For the values of $X_s$ and $X_\ell$ given in
Eq.~\eqref{eq:coexexample}, a direct integration of
Eq.~\eqref{eq:dS} yields
\begin{equation}
 \begin{aligned}
 \mathcal S_\ell-\mathcal S_s
 &=\frac{\pi}{2}\int_{X_s}^{X_\ell}
 \frac{(1+X)[1+z(X)]}{X(1+AX)}\,dX\\
 &\simeq112.70870.
 \end{aligned}
 \label{eq:entropyjumpIII}
\end{equation}
Multiplying this result by $\tau_{\rm tr}$, we find
$\sqrt{\omega}\,L\simeq3.20461$, in agreement with
the value obtained independently from the mass
difference in Eq.~\eqref{eq:latent}.

In Fig.~\ref{fig:swallowtail}(d), we examine the
dependence of the latent heat on the minimal length
parameter by keeping $A=0.03$ fixed. We observe that
the latent heat increases with $B$ over the interval
considered. For instance, increasing $B$ from $0.6$
to $0.8$ raises the transition temperature from
$0.02820547$ to $0.02843264$, while the corresponding
value of $\sqrt{\omega}\,L$ increases from $3.10854$
to $3.20461$.

We now encounter a situation which differs from
the one discussed in Sec.~\ref{sec:doubletransition}.
As $B$ approaches $0.810014$ from below, the small
black hole approaches the first Davies point, whereas
the large black hole remains well separated from it.
More explicitly, we find
\begin{equation}
 X_s\longrightarrow X_1\simeq0.89771,
 \qquad
 X_\ell\longrightarrow61.50535.
 \label{eq:limitingradiiIII}
\end{equation}
Substituting these limiting values into
Eq.~\eqref{eq:latent}, we obtain
\begin{equation}
 \sqrt{\omega}\,L\longrightarrow3.21555.
 \label{eq:finiteheatIII}
\end{equation}
Thus, the latent heat remains finite when the
intersection of the two locally stable branches
disappears.

The origin of this behaviour can be understood by
recalling that the small black hole reaches the
lower limit of its local stability at $X_1$.
At this point, the corresponding minimum of the
free energy merges with the neighbouring maximum,
while the minimum associated with the large black
hole persists. Consequently, neither the difference
between the horizon radii nor the entropy difference
vanishes in this limit.

One may then ask whether the latent heat can vanish
in case III when all three Davies points approach
each other. We address this question in the following
subsection.

\subsection{Scaling near the merger of three Davies points}
\label{sec:scaling}

In the previous subsection, we have seen that the latent
heat remains finite when the small black hole reaches
the first Davies point, provided that the other two
Davies points remain distinct. We now investigate
what happens when all three Davies points approach
each other. In particular, we wish to examine whether
the scaling behaviour obtained in cases I and II
is preserved in this limit.

For this purpose, we follow the path considered in
Fig.~\ref{fig:coalescence}(b), namely,
\begin{equation}
 A=A_\dagger-\varepsilon,\qquad
 B=B_D(X_\dagger;A),\qquad \varepsilon>0.
 \label{eq:path}
\end{equation}
The advantage of this choice is that the intermediate
maximum of the temperature remains at $X_\dagger$,
while the two neighbouring minima approach it from
opposite sides.

Let us introduce $x=X-X_\dagger$ and denote the
temperature along Eq.~\eqref{eq:path} by
$t(X,\varepsilon)$. Since $X_\dagger$ is a stationary
point of the temperature for any sufficiently small
value of $\varepsilon$, we have
\begin{equation}
 t_X(X_\dagger,\varepsilon)=0.
\end{equation}
Furthermore, at $\varepsilon=0$, the second and third
derivatives of the temperature with respect to $X$
also vanish. Consequently, the expansion of the
temperature in the vicinity of $X_\dagger$ reads
\begin{equation}
 \begin{aligned}
 t(X,\varepsilon)-t(X_\dagger,\varepsilon)
 ={}&-\frac{\kappa}{2}\varepsilon x^2+c_4x^4 + \mathcal O\big(\varepsilon^2x^2
 +\varepsilon|x|^3+|x|^5\big),
 \end{aligned}
 \label{eq:localT}
\end{equation}
where
\begin{align}
 \kappa
 &=-\left.\frac{d}{d\varepsilon}
 t_{XX}(X_\dagger,\varepsilon)
 \right|_{\varepsilon=0}
 \simeq0.02248294,
 \label{eq:triplekappa}\\
 c_4
 &=\frac{1}{24}
 \left.\frac{\partial^4t}{\partial X^4}
 \right|_\dagger
 \simeq1.91761\times10^{-5}.
 \label{eq:triplec}
\end{align}

A comparison of Eq.~\eqref{eq:localT} with
Eq.~\eqref{eq:doubleexpansion} reveals an important
difference between the two coalescence processes.
In cases I and II, the leading contributions to the
temperature expansion are linear and cubic in $x$,
whereas in the present case they are quadratic and
quartic. Nevertheless, in both expansions the two
leading terms become comparable when
$x$ is of the order of the square root of the
distance from the coalescence point along the
chosen path.

Differentiating Eq.~\eqref{eq:localT} with respect
to $X$, we obtain the locations of the three
Davies points as
\begin{equation}
 \begin{aligned}
 X_1&=X_\dagger-\lambda\sqrt{\varepsilon}
 +\mathcal O(\varepsilon),\\
 X_2&=X_\dagger,\\
 X_3&=X_\dagger+\lambda\sqrt{\varepsilon}
 +\mathcal O(\varepsilon),
 \end{aligned}
 \qquad
 \lambda=\sqrt{\frac{\kappa}{4c_4}}.
 \label{eq:tripleDavies}
\end{equation}
Accordingly, we introduce the dimensionless variable
$y$ through $x=\lambda\sqrt{\varepsilon}\,y$ and
rewrite Eq.~\eqref{eq:localT} in the following form,
\begin{equation}
 \frac{t(X,\varepsilon)-t(X_\dagger,\varepsilon)}
 {c_4\lambda^4\varepsilon^2}
 =\Phi(y)+\mathcal O(\sqrt{\varepsilon}),
 \qquad
 \Phi(y)=y^4-2y^2.
 \label{eq:Phi}
\end{equation}
The function $\Phi(y)$ has two minima at $y=\pm1$
and a maximum at $y=0$. Thus, the small and large
black holes with positive heat capacities are
located in the intervals $-1<y_s<0$ and $y_\ell>1$,
respectively.

\begin{figure}[!htbp]
 \centering
 \includegraphics[width=\linewidth]{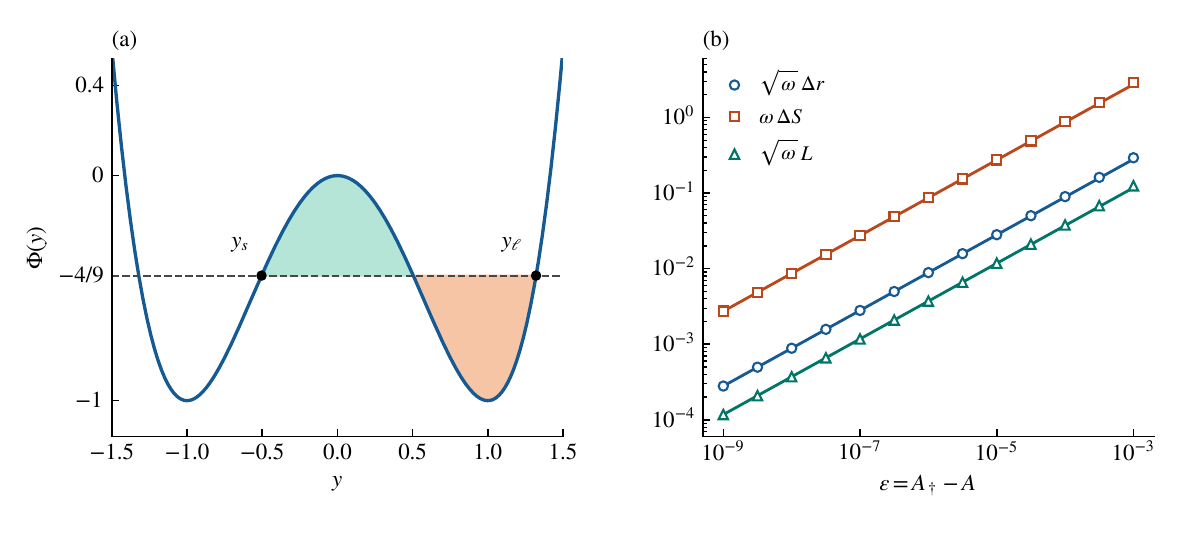}
 \caption{(a) Maxwell's equal area construction for
 the limiting temperature profile
 $\Phi(y)=y^4-2y^2$. The horizontal dashed line
 corresponds to $\Phi_{\rm tr}=-4/9$, and the dots
 indicate the two coexisting configurations.
 (b) Horizon radius difference, entropy difference
 and latent heat as functions of $\varepsilon$
 along the path defined in Eq.~\eqref{eq:path}.
 The symbols are obtained by solving
 Eq.~\eqref{eq:coexist} numerically with the full
 EGUP temperature and entropy. The solid lines
 represent the analytical expressions given in
 Eq.~\eqref{eq:scaling}, without any fitting
 of the amplitudes.}
 \label{fig:scaling}
\end{figure}

In order to determine the scaled transition
temperature, we once again make use of Maxwell's
equal area construction. Since the entropy derivative
is finite and positive at $X_\dagger$, to the lowest
order in $\varepsilon$, we obtain
\begin{equation}
 \begin{aligned}
 \Phi(y_s)&=\Phi(y_\ell)=\Phi_{\rm tr},\\
 \int_{y_s}^{y_\ell}
 [\Phi(y)-\Phi_{\rm tr}]\,dy&=0.
 \end{aligned}
 \label{eq:scaledarea}
\end{equation}
It is convenient to introduce two auxiliary
quantities, $p$ and $h$, such that
\begin{equation}
 y_s=p-h,\qquad y_\ell=p+h.
\end{equation}
Substituting these expressions into Eq.~\eqref{eq:scaledarea} and discarding the symmetric solution $p=0$, for which the two configurations have opposite temperature slopes, we find
\begin{equation}
 p^2+h^2=1,\qquad
 5p^2+h^2=\frac{5}{3}.
 \label{eq:tripleph}
\end{equation}
The solution satisfying the local stability
conditions is given by
\begin{equation}
 p=\frac{1}{\sqrt6},\qquad
 h=\sqrt{\frac56}.
\end{equation}
Hence,
\begin{equation}
 y_s=\frac{1-\sqrt5}{\sqrt6},\qquad
 y_\ell=\frac{1+\sqrt5}{\sqrt6},\qquad
 \Phi_{\rm tr}=-\frac49.
 \label{eq:scaledroots}
\end{equation}
The corresponding equal area construction is
illustrated in Fig.~\ref{fig:scaling}(a).

We should point out that, although the limiting
temperature profile in Eq.~\eqref{eq:Phi} is an
even function of $y$, the two coexisting black
holes are not symmetrically located with respect
to $X_\dagger$. This can be seen more explicitly
by returning to the original variable $X$,
\begin{align}
 X_s&=X_\dagger
 +\lambda\frac{1-\sqrt5}{\sqrt6}
 \sqrt{\varepsilon}
 +\mathcal O(\varepsilon),
 \label{eq:tripleXs}\\
 X_\ell&=X_\dagger
 +\lambda\frac{1+\sqrt5}{\sqrt6}
 \sqrt{\varepsilon}
 +\mathcal O(\varepsilon).
 \label{eq:tripleXl}
\end{align}
The transition temperature is then given by
\begin{equation}
 \tau_{\rm tr}
 =t(X_\dagger,\varepsilon)
 -\frac49c_4\lambda^4\varepsilon^2
 +\mathcal O(\varepsilon^{5/2}).
 \label{eq:tripleTtr}
\end{equation}

At this stage, it is interesting to reconsider the
ratio introduced in Eq.~\eqref{eq:doubleratio}.
Using Eqs.~\eqref{eq:tripleDavies},
\eqref{eq:tripleXs} and \eqref{eq:tripleXl},
we obtain
\begin{equation}
 \lim_{\varepsilon\to0^+}
 \frac{X_\ell-X_s}{X_3-X_1}
 =\sqrt{\frac56}.
 \label{eq:tripleratio}
\end{equation}
In cases I and II, the corresponding ratio was
found to be $\sqrt3$. Thus, even though the
separations between the Davies points and between
the coexisting configurations vanish with the same
exponent, their relative magnitudes differ in the
two coalescence processes.

For convenience, let us define
\begin{equation}
 q=\lambda\sqrt{\frac{10}{3}}.
\end{equation}
It follows from Eqs.~\eqref{eq:tripleXs} and
\eqref{eq:tripleXl} that
\begin{equation}
 X_\ell-X_s
 =q\sqrt{\varepsilon}+\mathcal O(\varepsilon).
 \label{eq:tripleDeltaX}
\end{equation}
Following the same procedure as in
Sec.~\ref{sec:doubletransition}, we obtain
\begin{equation}
 \begin{aligned}
 \sqrt{\omega}\,\Delta r_h
 &\sim\frac{q}{2\sqrt{X_\dagger}}
 \sqrt{\varepsilon}
 \simeq8.853776\sqrt{\varepsilon},\\
 \omega\Delta S
 &\sim q\mathcal S'_\dagger
 \sqrt{\varepsilon}
 \simeq86.473483\sqrt{\varepsilon},\\
 \sqrt{\omega}\,L
 &\sim t_\dagger q\mathcal S'_\dagger
 \sqrt{\varepsilon}
 \simeq3.716537\sqrt{\varepsilon},
 \end{aligned}
 \label{eq:scaling}
\end{equation}
where $\mathcal S'_\dagger$ denotes the entropy
derivative evaluated at
$(X_\dagger,A_\dagger,B_\dagger)$.

In Fig.~\ref{fig:scaling}(b), we compare our
analytical results with those obtained from the
numerical solutions of the coexistence equations.
As $\varepsilon$ decreases, the numerical results
approach the analytical curves. The swallowtail
shrinks and the entropy discontinuity disappears
in the limit $\varepsilon\to0^+$.

Interestingly, the exponent $1/2$ obtained for
all three quantities coincides with the one found
in cases I and II, although the heat capacity
diverges with different exponents at the two
types of coalescence points. The origin of this
agreement can be traced back to the balance
between the leading terms in
Eqs.~\eqref{eq:doubleexpansion} and
\eqref{eq:localT}. We recall that the above
scaling laws have been derived along the
particular paths specified in our analysis.

There is, however, a further point which deserves
attention. Does the vanishing of the latent heat
necessarily imply that the two locally stable
black holes merge into a thermodynamically stable
configuration?

To answer this question, let us examine the
Helmholtz free energy at the coalescence point.
From Eqs.~\eqref{eq:fstationary} and
\eqref{eq:tquartic}, we obtain
\begin{equation}
 \begin{aligned}
 &f(X;t_\dagger)-f(X_\dagger;t_\dagger) = \frac{c_4\mathcal S'_\dagger}{5}
 (X-X_\dagger)^5
 +\mathcal O\big((X-X_\dagger)^6\big).
 \end{aligned}
 \label{eq:triplefreecritical}
\end{equation}
In cases I and II, the leading contribution to
the free energy at the coalescence point was
proportional to $(X-X_c)^4$, with a positive
coefficient, as given in
Eq.~\eqref{eq:doublefreecritical}.
In the present case, the leading contribution
is of fifth order and changes sign across
$X_\dagger$. Consequently, $X_\dagger$ is a
stationary point of inflection of the Helmholtz
free energy.

The path in Eq.~\eqref{eq:path} keeps the intermediate temperature
maximum at $X_\dagger$. We now relax this restriction to determine
whether the exponent $1/2$ depends on this choice.

\subsection{Path dependence of the scaling exponents}
\label{sec:pathdependence}

Let us recall that the interval
$B_{\min}<B<B_{\max}$, within which three distinct
Davies points exist, shrinks as
$(A_\dagger-A)^{3/2}$. Consequently, the requirement
that all three Davies points remain distinct until
they coalesce restricts the possible variations
of the deformation parameters. With
$\varepsilon=A_\dagger-A$, we first consider a
family of paths of the form
\begin{equation}
 B=B_D(X_\dagger;A)
 +b\varepsilon^{3/2}
 +o(\varepsilon^{3/2}),
 \label{eq:generalpath}
\end{equation}
where $b$ is a finite constant whose admissible
range will be determined below. The particular
path employed in the previous subsection is
recovered by setting $b=0$ and omitting the
higher-order terms.

For $b\neq0$, $X_\dagger$ is no longer a stationary
point of the temperature for $\varepsilon>0$.
Consequently, a term linear in $x=X-X_\dagger$
appears in the expansion of the temperature.
Retaining the leading contributions, we obtain
\begin{equation}
 \begin{aligned}
 &t(X;A,B)-t(X_\dagger;A,B) = b\,t_{XB}^{\dagger}
 \varepsilon^{3/2}x
 -\frac{\kappa}{2}\varepsilon x^2
 +c_4x^4+o(\varepsilon^2),
 \end{aligned}
 \label{eq:generalTexp}
\end{equation}
where $x=\mathcal O(\sqrt{\varepsilon})$ and
\begin{equation}
 t_{XB}^{\dagger}
 =\left.\frac{\partial^2t}
 {\partial X\,\partial B}\right|_\dagger.
\end{equation}
The coefficients $\kappa$ and $c_4$ are given
in Eqs.~\eqref{eq:triplekappa} and
\eqref{eq:triplec}, respectively.

Introducing once again
$x=\lambda\sqrt{\varepsilon}\,y$, we find
\begin{equation}
 \frac{t(X;A,B)-t(X_\dagger;A,B)}
 {c_4\lambda^4\varepsilon^2}
 =\Phi_d(y)+o(1),
 \label{eq:generalPhi}
\end{equation}
where
\begin{equation}
 \Phi_d(y)=y^4-2y^2+dy,
 \qquad
 d=\frac{b\,t_{XB}^{\dagger}}
 {c_4\lambda^3}.
 \label{eq:asymmetricPhi}
\end{equation}
We note that the additional term in
Eq.~\eqref{eq:asymmetricPhi} removes the symmetry
of the limiting temperature profile with respect
to $y=0$.

The locations of the Davies points in the scaled
variable are determined by
\begin{equation}
 4y^3-4y+d=0.
 \label{eq:generalDavies}
\end{equation}
Requiring the discriminant of this cubic equation
to be positive, we obtain
\begin{equation}
 -\frac{8}{3\sqrt3}<d<\frac{8}{3\sqrt3}.
 \label{eq:threeDaviesrange}
\end{equation}
However, as we have already seen in
Sec.~\ref{sec:coexistence}, the existence of three
Davies points does not guarantee the coexistence
of two locally stable black holes.

Let us now determine the range of $d$ for which
the two locally stable branches have equal free
energies at a common temperature. To the lowest
order in $\varepsilon$, the coexistence conditions
read
\begin{equation}
 \begin{aligned}
 \Phi_d(y_s)&=\Phi_d(y_\ell)=\eta,\\
 \int_{y_s}^{y_\ell}
 [\Phi_d(y)-\eta]\,dy&=0,
 \end{aligned}
 \label{eq:generalMaxwell}
\end{equation}
where $\eta$ denotes the scaled transition
temperature. Following the same procedure as in
the previous subsection, we set
$y_s=p-h$ and $y_\ell=p+h$, with $h>0$.
The equality of the temperatures yields
\begin{equation}
 4p(p^2+h^2-1)+d=0.
 \label{eq:pathph1}
\end{equation}
On the other hand, performing the integration
in Eq.~\eqref{eq:generalMaxwell} and making use
of Eq.~\eqref{eq:pathph1}, we obtain
\begin{equation}
 5p^2+h^2=\frac53.
 \label{eq:pathph2}
\end{equation}
Interestingly, the latter relation is identical
to the one obtained for $d=0$. Eliminating $h$
between Eqs.~\eqref{eq:pathph1} and
\eqref{eq:pathph2}, we find
\begin{equation}
 16p^3-\frac83p=d,
 \qquad
 h=\sqrt{\frac53-5p^2}.
 \label{eq:pathsolution}
\end{equation}

In order to select the physically relevant solution
of Eq.~\eqref{eq:pathsolution}, we have to impose
the local stability condition on both branches.
A straightforward calculation gives
\begin{align}
 \Phi'_d(y_s)
 &=8h^2\left(p-\frac h5\right),
 \label{eq:pathstabilitys}\\
 \Phi'_d(y_\ell)
 &=8h^2\left(p+\frac h5\right).
 \label{eq:pathstabilityl}
\end{align}
Since both derivatives have to be positive, we
must have $p>h/5$. Combining this inequality with
the requirement $h^2>0$, we obtain
\begin{equation}
 \frac{1}{\sqrt{18}}<p<\frac{1}{\sqrt3}.
 \label{eq:pathprange}
\end{equation}
Consequently, the range of $d$ for which the
two locally stable black holes coexist is given by
\begin{equation}
 -\frac{16}{27\sqrt2}<d<
 \frac{8}{3\sqrt3}.
 \label{eq:coexistencedrange}
\end{equation}

A comparison of Eqs.~\eqref{eq:threeDaviesrange}
and \eqref{eq:coexistencedrange} reveals that the
interval admitting three Davies points is wider
than the one allowing a first-order phase transition
between the two interior branches. Thus, the
distinction discussed in Sec.~\ref{sec:coexistence}
persists arbitrarily close to the merger of the
three Davies points.

These bounds apply to the limiting profile. At either endpoint,
higher-order terms determine the behaviour at finite $\varepsilon$.
For any fixed value of $d$ in the interior of
the interval given in Eq.~\eqref{eq:coexistencedrange},
$h$ remains finite and positive. Accordingly,
\begin{equation}
 X_\ell-X_s
 =2\lambda h\sqrt{\varepsilon}
 +o(\sqrt{\varepsilon}),
 \label{eq:pathDeltaX}
\end{equation}
and the corresponding thermodynamic quantities
behave as
\begin{equation}
 \begin{aligned}
 \sqrt{\omega}\,\Delta r_h
 &\sim\frac{\lambda h}{\sqrt{X_\dagger}}
 \varepsilon^{1/2},\\
 \omega\Delta S
 &\sim2\lambda h\mathcal S'_\dagger
 \varepsilon^{1/2},\\
 \sqrt{\omega}\,L
 &\sim2\lambda h t_\dagger\mathcal S'_\dagger
 \varepsilon^{1/2}.
 \end{aligned}
 \label{eq:pathhalf}
\end{equation}
We thus find that the exponent $1/2$ obtained
in the preceding subsection is preserved for
a continuous family of paths. The corresponding
amplitudes, however, depend on the choice of
the path through $h$. In particular, setting
$d=0$, we recover $h=\sqrt{5/6}$ and hence
Eq.~\eqref{eq:scaling}.

There is an interesting exception to the above
behaviour. As $d$ approaches $8/(3\sqrt3)$,
$p$ tends to $1/\sqrt3$ and $h$ vanishes.
In this limit, the amplitudes in
Eq.~\eqref{eq:pathhalf} also vanish, and the
rate at which the coalescence curve is approached
becomes relevant.

To examine this limiting case, we consider the
following family of paths,
\begin{equation}
 A=A_\dagger-\varepsilon,\qquad
 B=B_{\min}(A)+K\varepsilon^\rho,
 \qquad K>0,
 \label{eq:tangentpath}
\end{equation}
where $\rho>3/2$. Here, $B_{\min}(A)$ denotes
the lower coalescence curve along which the
second and third Davies points merge. Since
the separation between $B_{\max}$ and $B_{\min}$
is of the order of $\varepsilon^{3/2}$, the paths
specified in Eq.~\eqref{eq:tangentpath} approach
the lower coalescence curve from within the
region admitting three Davies points.

Let $X_b$ denote the location of the double
Davies point at a given value of $A$ on this
curve. By definition,
\begin{equation}
 t_X(X_b;A,B_{\min})=
 t_{XX}(X_b;A,B_{\min})=0.
 \label{eq:tangentconditions}
\end{equation}
It is now more convenient to expand the temperature
around $X_b$ instead of $X_\dagger$. Introducing
$u=X-X_b$ and $\Delta B=B-B_{\min}(A)$, we have
\begin{equation}
 \begin{aligned}
 &t(X;A,B)-t(X_b;A,B) = t_{XB}^{(b)}\Delta B\,u
 +\frac{t_{XXX}^{(b)}}{6}u^3
 +\mathcal O\big(
 (\Delta B)^2|u|+\Delta B\,u^2+u^4\big),
 \end{aligned}
 \label{eq:tangentexpansion}
\end{equation}
where the superscript $(b)$ indicates that the
derivatives are evaluated at
$(X_b,A,B_{\min}(A))$.

As the three Davies points approach each other,
$t_{XB}^{(b)}$ tends to the finite negative value
$t_{XB}^{\dagger}$. The third-order derivative
of the temperature, on the other hand, vanishes
at the merger. In order to determine its leading
behaviour, we recall that
\begin{equation}
 X_b-X_\dagger
 =\frac{\lambda}{\sqrt3}\sqrt{\varepsilon}
 +\mathcal O(\varepsilon).
 \label{eq:tangentXb}
\end{equation}
Indeed, the two extrema of $B_D$ satisfy $A=A_D(X)$, and
$\lambda^2=3/K_D=-6/A_D''(X_\dagger)$ follows by expanding the Davies
condition about the merger. Expanding $t_{XXX}^{(b)}$ around the triple
coalescence point, we obtain
\begin{equation}
 \begin{aligned}
 t_{XXX}^{(b)}
 &=24c_4(X_b-X_\dagger)
 +\mathcal O(\varepsilon)\\
 &=8\sqrt3\,c_4\lambda\sqrt{\varepsilon}
 +\mathcal O(\varepsilon).
 \end{aligned}
 \label{eq:tangentthird}
\end{equation}

The leading terms in Eq.~\eqref{eq:tangentexpansion}
have the same form as those encountered in
Sec.~\ref{sec:doubletransition}. Applying Maxwell's
equal area condition, we find
\begin{equation}
 X_\ell-X_s
 \sim2\sqrt{
 -\frac{6K t_{XB}^{(b)}}{t_{XXX}^{(b)}}}
 \,\varepsilon^{\rho/2}.
 \label{eq:tangentseparation}
\end{equation}
Substitution of Eq.~\eqref{eq:tangentthird}
into Eq.~\eqref{eq:tangentseparation} yields
\begin{equation}
 X_\ell-X_s
 \sim Q_K\varepsilon^{\rho/2-1/4},
 \label{eq:tangentDeltaX}
\end{equation}
where
\begin{equation}
 Q_K=
 2\sqrt{-\frac{3K t_{XB}^{\dagger}}
 {4\sqrt3\,c_4\lambda}}.
 \label{eq:tangentamplitude}
\end{equation}
We note that the condition $\rho>3/2$ ensures
that $|u|/\sqrt{\varepsilon}\to0$. Consequently,
the fourth-order contribution in
Eq.~\eqref{eq:tangentexpansion} is of higher
order than the cubic one, justifying the expansion
employed above.

It follows that
\begin{equation}
 \begin{aligned}
 \sqrt{\omega}\,\Delta r_h
 &\sim\frac{Q_K}{2\sqrt{X_\dagger}}
 \varepsilon^\gamma,\\
 \omega\Delta S
 &\sim Q_K\mathcal S'_\dagger
 \varepsilon^\gamma,\\
 \sqrt{\omega}\,L
 &\sim Q_Kt_\dagger\mathcal S'_\dagger
 \varepsilon^\gamma,
 \end{aligned}
 \label{eq:tangentscaling}
\end{equation}
with
\begin{equation}
 \gamma=\frac{\rho}{2}-\frac14,
 \qquad \rho>\frac32.
 \label{eq:pathgamma}
\end{equation}
For instance, we obtain $\gamma=3/4$ for
$\rho=2$, whereas $\rho=5/2$ gives $\gamma=1$.

It is worth mentioning that, although
Eq.~\eqref{eq:pathgamma} formally gives
$\gamma=1/2$ for $\rho=3/2$, the fourth-order
term in the temperature expansion can no longer
be neglected in this case. The corresponding
amplitudes have to be determined from the full
quartic profile in Eq.~\eqref{eq:asymmetricPhi}.

In order to verify our analytical findings,
we have solved the coexistence equations
numerically by employing the full EGUP temperature
and entropy. In addition to the path considered
in Sec.~\ref{sec:scaling}, we have chosen $K=20$
and $\rho=3/2$, $2$ and $5/2$ in
Eq.~\eqref{eq:tangentpath}. For each value of
$\varepsilon$, we have determined $B_{\min}(A)$
directly from the coalescence conditions, without
employing its asymptotic expansion.

At the lower merger, the double root of Eq.~\eqref{eq:generalDavies}
is $y=1/\sqrt3$, so that $d=8/(3\sqrt3)$. For $\rho=3/2$,
the displacement $K\varepsilon^{3/2}$ from this curve changes
$d$ by $K t_{XB}^{\dagger}/(c_4\lambda^3)$. Thus, the above choice of $K$ corresponds
to $d\simeq0.906909$. Using
Eq.~\eqref{eq:pathhalf}, we obtain
\begin{equation}
 \begin{aligned}
 \sqrt{\omega}\,\Delta r_h
 &\sim5.247164\,\varepsilon^{1/2},\\
 \omega\Delta S
 &\sim51.248252\,\varepsilon^{1/2},\\
 \sqrt{\omega}\,L
 &\sim2.202594\,\varepsilon^{1/2}.
 \end{aligned}
 \label{eq:pathnumericalhalf}
\end{equation}
A comparison with Eq.~\eqref{eq:scaling} shows
that the amplitudes change considerably, although
the exponent remains the same.

For $\rho=2$ and $5/2$, we find
\begin{equation}
 \begin{aligned}
 \sqrt{\omega}\,\Delta r_h
 &\sim5.076515\,\varepsilon^\gamma,\\
 \omega\Delta S
 &\sim49.581551\,\varepsilon^\gamma,\\
 \sqrt{\omega}\,L
 &\sim2.130961\,\varepsilon^\gamma,
 \end{aligned}
 \label{eq:pathnumericalgeneral}
\end{equation}
where $\gamma=3/4$ and $1$, respectively.
The equality of the amplitudes for these two
paths follows from the fact that we have chosen
the same value of $K$ in both calculations.

\begin{figure}[!htbp]
 \centering
 \includegraphics[width=\linewidth]{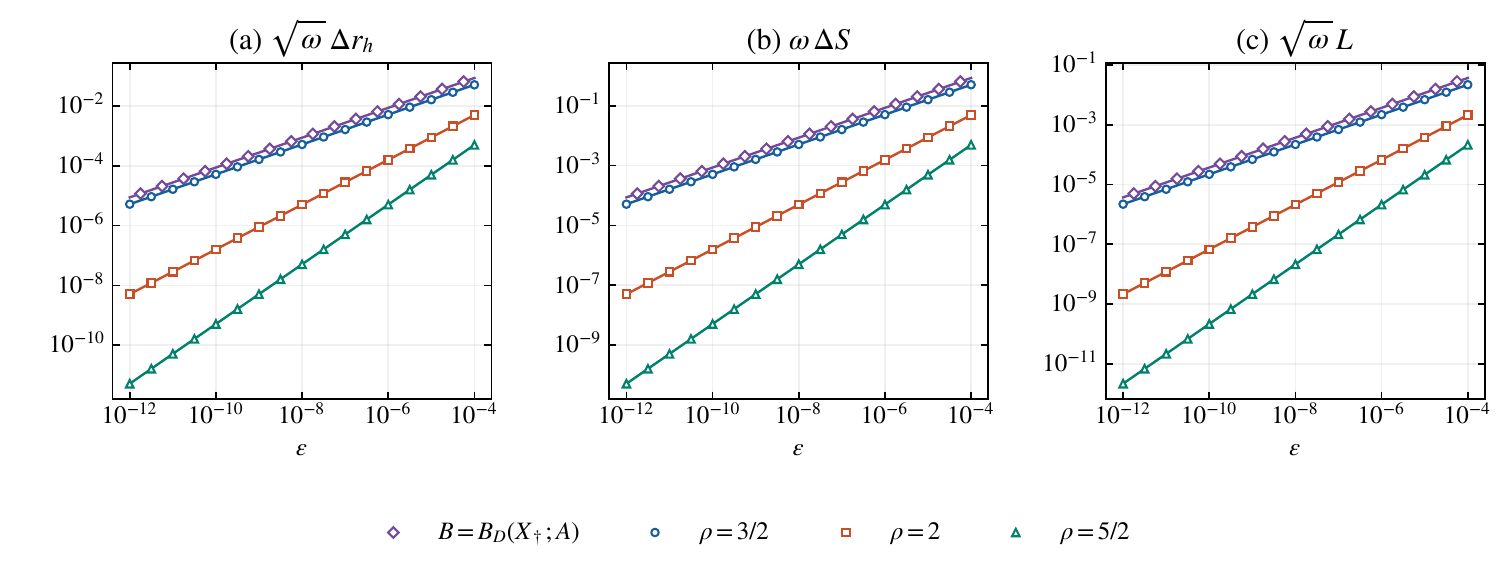}
 \caption{Path dependence of (a) the horizon
 radius difference, (b) the entropy discontinuity
 and (c) the latent heat in the vicinity of the
 merger of three Davies points. The diamonds
 correspond to $B=B_D(X_\dagger;A)$, while the
 circles, squares and triangles represent the
 paths $B=B_{\min}(A)+20\varepsilon^\rho$ with
 $\rho=3/2$, $2$ and $5/2$, respectively.
 The symbols are obtained from the numerical
 solutions of the full coexistence equations.
 The solid lines represent the analytical
 expressions given in Eqs.~\eqref{eq:scaling},
 \eqref{eq:pathnumericalhalf} and
 \eqref{eq:pathnumericalgeneral}, without fitting
 the amplitudes. Both axes are logarithmic.}
 \label{fig:pathscaling}
\end{figure}

In Fig.~\ref{fig:pathscaling}, we compare the
analytical expressions with the numerical results
obtained for 33 logarithmically spaced values of
$\varepsilon$ in the interval
$10^{-12}\leq\varepsilon\leq10^{-4}$ for each
path. Since the two coexisting configurations
become increasingly close to each other, we
have carried out the calculations using
100-digit arithmetic and repeated them with
135-digit precision. We retained only solutions with
$X_s<X_\ell$ and positive temperature slopes at both radii.
The fitted exponents were unchanged at the precision quoted in
Table~\ref{tab:pathscaling}.

As a further check, we have determined the
exponents independently by fitting the numerical
results to a power law in the interval
$10^{-12}\leq\varepsilon\leq10^{-9}$.
The results are presented in
Table~\ref{tab:pathscaling}.

\begin{table}[!htbp]
 \centering
 \caption{Scaling exponents obtained from the
 numerical solutions of the coexistence equations
 along four different paths approaching the
 merger of three Davies points. In the last
 three rows, $B=B_{\min}(A)+20\varepsilon^\rho$.
 The last column gives the analytical predictions.}
 \label{tab:pathscaling}
 \small
 \begin{tabular}{ccccc}
 \hline\hline
 Path & $\Delta r_h$ & $\Delta S$ & $L$
 & Analytical\\
 \hline
 $B=B_D(X_\dagger;A)$
 & 0.50000453 & 0.50000621 & 0.50000621
 & $1/2$\\
 $\rho=3/2$
 & 0.49999893 & 0.50000108 & 0.50000108
 & $1/2$\\
 $\rho=2$
 & 0.74999987 & 0.75000224 & 0.75000224
 & $3/4$\\
 $\rho=5/2$
 & 0.99999976 & 1.00000213 & 1.00000213
 & $1$\\
 \hline\hline
 \end{tabular}
\end{table}

As can be seen from Table~\ref{tab:pathscaling},
the numerical results agree very well with the
analytical predictions for all four paths.
In particular, the same coalescence point can
be approached with different rates of disappearance
of the entropy discontinuity and the latent heat.

Finally, we should distinguish the exponents
obtained here from those characterizing the
divergence of the heat capacity in
Sec.~\ref{sec:exponents}. The latter are determined
by the order of the first nonvanishing derivative
of the temperature with respect to the horizon
radius at fixed deformation parameters. In the
present case, we follow the coexisting black hole
configurations as the deformation parameters
are varied simultaneously. The resulting exponents
therefore characterize the approach to the
coalescence point along the prescribed paths.
Their path dependence does not imply the
existence of different universality classes
at the same point.

\subsection{Thermodynamic role of the minimum horizon radius}
\label{sec:boundary}

In case III the temperature at the minimum admissible radius is finite. We now examine whether the lower bound can compete with the two interior minima of the free energy.

We denote the temperature and free energy at this radius by
\begin{equation}
 t_g=t(X_g),\qquad
 f_g(\tau)=m(X_g)-\tau\mathcal S(X_g).
 \label{eq:boundaryfree}
\end{equation}
Since $z(X_g)=0$, we have
\begin{equation}
 t_g=\frac{(2X_g-1)(1+AX_g)}
 {4\pi\sqrt{X_g}(1+X_g)}.
 \label{eq:boundarytemperature}
\end{equation}
We recall that $X_g>1/2$ in case III and, hence,
$t_g>0$.

Let us first examine the temperature in the immediate
vicinity of $X_g$. Introducing $u=X-X_g$, where
$u\geq0$, we obtain
\begin{equation}
 z(X_g+u)
 =\frac{\sqrt B}{X_g}\sqrt u
 +\mathcal O(u^{3/2}).
 \label{eq:boundaryz}
\end{equation}
Accordingly, the temperature behaves as
\begin{equation}
 t(X_g+u)
 =t_g-\frac{t_g\sqrt B}{X_g}\sqrt u
 +\mathcal O(u).
 \label{eq:boundaryTexp}
\end{equation}
On the other hand, the entropy derivative remains
finite at the lower bound,
\begin{equation}
 \mathcal S'_g
 =\frac{\pi(1+X_g)}
 {2X_g(1+AX_g)}>0.
 \label{eq:boundaryS}
\end{equation}
It then follows from Eq.~\eqref{eq:fstationary} that
\begin{equation}
 f(X_g+u;\tau)-f_g(\tau)
 =(t_g-\tau)\mathcal S'_g u
 +\mathcal O(u^{3/2}).
 \label{eq:boundaryexpansion}
\end{equation}

Since only positive variations of $X-X_g$ are
allowed, Eq.~\eqref{eq:boundaryexpansion} implies
that $X_g$ is a one-sided local minimum of the
free energy for $\tau<t_g$. For $\tau>t_g$, the
free energy decreases as we move away from the
lower bound. The particular case $\tau=t_g$
requires a separate consideration, since the
linear term in Eq.~\eqref{eq:boundaryexpansion}
vanishes. In this case, retaining the next leading
term, we find
\begin{equation}
f(X_g+u;t_g)-f_g(t_g)=-\frac{2t_g\sqrt B}{3X_g}
 \mathcal S'_g u^{3/2}
 +\mathcal O(u^2).
 \label{eq:boundarycritical}
\end{equation}
Thus, even when the temperature of the black hole
at the lower bound coincides with that of the heat
bath, the free energy decreases for an infinitesimal
increase in the horizon radius.

At this point, we should distinguish between a
minimum of the free energy subject to the constraint
$X\geq X_g$ and a black hole in thermal equilibrium
with its surroundings. For $\tau<t_g$, the former
condition is satisfied at $X_g$, although
$t(X_g)\neq\tau$. Whether such a configuration
can be maintained at the lower bound depends on
the physical mechanism responsible for preventing
a further decrease in the horizon radius. The EGUP
prescription adopted in the present work does not
specify this mechanism.

With this reservation in mind, let us investigate
how the inclusion of the lower bound in the free
energy minimization affects the phase structure
discussed in the preceding subsections. At the
transition temperature, we define
\begin{equation}
 \Delta f_g
 =f_{\rm tr}-f_g(\tau_{\rm tr}),
 \label{eq:boundarygap}
\end{equation}
where
\begin{equation}
 f_{\rm tr}
 =f(X_s;\tau_{\rm tr})
 =f(X_\ell;\tau_{\rm tr}).
\end{equation}
Making use of Eq.~\eqref{eq:fstationary}, we can
alternatively express Eq.~\eqref{eq:boundarygap} as
\begin{equation}
 \Delta f_g
 =\int_{X_g}^{X_s}
 [t(X)-\tau_{\rm tr}]\mathcal S'(X)\,dX.
 \label{eq:boundaryintegral}
\end{equation}
An advantage of this expression is that it is
independent of the choice of the integration
constant in the entropy.

For $\Delta f_g<0$, the two coexisting black holes
have a lower free energy than the configuration
at $X_g$. For $\Delta f_g>0$, the situation is
reversed. In the latter case, the intersection
of the two interior branches takes place at a
free energy higher than that of the lower bound.

Let us reconsider the example discussed in
Sec.~\ref{sec:swallowtail}. For $A=0.03$ and
$B=0.8$, we obtain
\begin{equation}
 X_g\simeq0.81967213,\qquad
 t_g\simeq0.03164185.
\end{equation}
Since $\tau_{\rm tr}\simeq0.02843264<t_g$,
the lower bound is a one-sided local minimum
of the free energy. Nevertheless, a numerical
evaluation of Eq.~\eqref{eq:boundaryintegral}
gives
\begin{equation}
 \Delta f_g\simeq-8.10840\times10^{-5}.
 \label{eq:boundarynegative}
\end{equation}
Hence, the two coexisting black holes are
thermodynamically preferred over the boundary
configuration within the constrained free energy
description.

Interestingly, a small increase in the minimal
length parameter changes this conclusion. Keeping
$A=0.03$ fixed and setting $B=0.805$, we find
\begin{equation}
 \Delta f_g\simeq4.18373\times10^{-5}.
 \label{eq:boundarypositive}
\end{equation}
Although the two interior branches still intersect,
the free energy at the minimum horizon radius is
now lower than their common value.

\begin{figure}[!htbp]
 \centering
 \includegraphics[width=\linewidth]{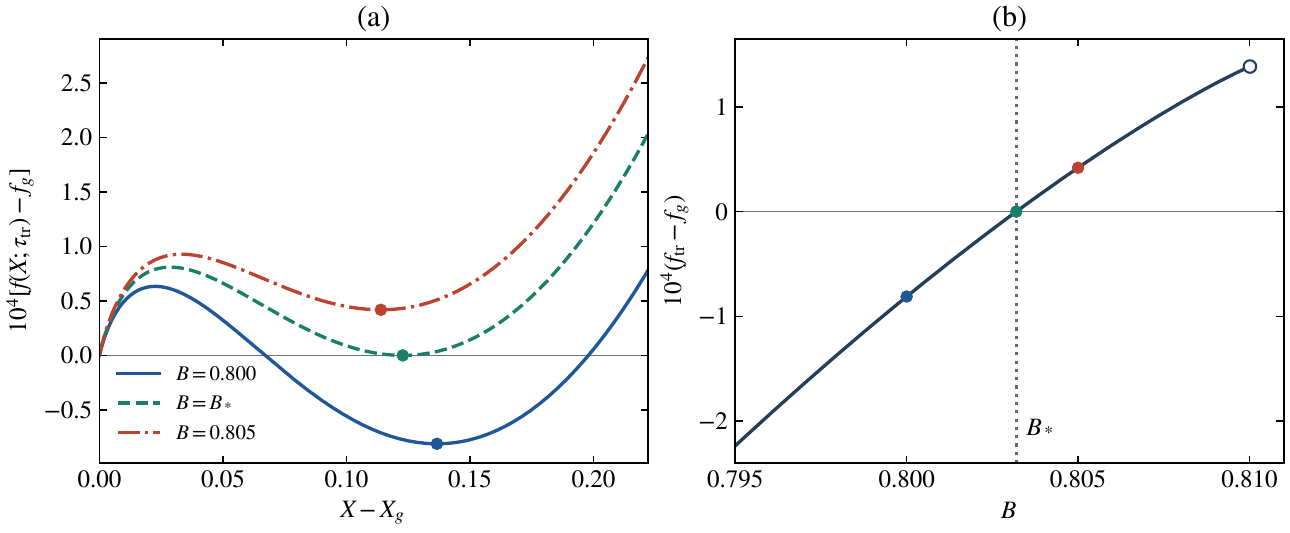}
 \caption{Thermodynamic behaviour in the vicinity
 of the minimum horizon radius for $A=0.03$.
 (a) Helmholtz free energy relative to its value
 at $X_g$, evaluated at the corresponding transition
 temperature for three different values of $B$.
 The filled dots indicate the local minima associated
 with the small black holes. (b) Difference between
 the common free energy of the two coexisting black
 holes and that of the boundary configuration as
 a function of $B$. The vertical dotted line marks
 $B=B_*$, while the open circle corresponds to the
 limit $X_s\to X_1$.}
 \label{fig:boundary}
\end{figure}

In Fig.~\ref{fig:boundary}(a), we plot the free
energy relative to its value at $X_g$ for three
different values of $B$. The change in the relative
depths of the two minima can clearly be seen.
In order to determine the value of $B$ at which
they become equal, we solve Eq.~\eqref{eq:coexist}
together with
\begin{equation}
 \Delta f_g=0.
 \label{eq:boundaryequal}
\end{equation}
For $A=0.03$, we obtain
\begin{equation}
 B_*\simeq0.80319705,\qquad
 \tau_*\simeq0.02843677.
 \label{eq:boundarythreshold}
\end{equation}
The corresponding values of $X$ are
\begin{equation}
 \begin{aligned}
 X_g&\simeq0.82302867,\\
 X_s&\simeq0.94580698,\\
 X_\ell&\simeq61.41974587.
 \end{aligned}
 \label{eq:boundarythree}
\end{equation}
At this particular value of $B$, we have
\begin{equation}
 f_g(\tau_*)=f(X_s;\tau_*)=f(X_\ell;\tau_*).
 \label{eq:boundarythreefree}
\end{equation}
We should emphasize that the equality of these
three free energies alone is insufficient to
identify an equilibrium triple point, since
$t_g\simeq0.0318532$ differs from $\tau_*$.

As illustrated in Fig.~\ref{fig:boundary}(b),
$B_*$ is smaller than the limiting value
$B\simeq0.810014$ obtained in
Sec.~\ref{sec:swallowtail}. Consequently, in the
interval
\begin{equation}
 B_*<B<B_{\rm lim},\qquad B_{\rm lim}\simeq0.81001389,
 \label{eq:boundaryinterval}
\end{equation}
the two interior branches continue to intersect,
although their common free energy exceeds that
of the boundary configuration.
The distinction between these two limiting values
arises from the fact that the loss of global
preference and the loss of local stability occur
at different values of the deformation parameter
when the lower bound is admitted in the minimization.

Finally, let us reconsider the merger of the three
Davies points in the light of the above discussion.
At $A=A_\dagger$ and $B=B_\dagger$, the temperature
decreases monotonically from $X_g$ to $X_\dagger$
and increases thereafter. Consequently,
$t(X)>t_\dagger$ for $X_g\leq X<X_\dagger$.
Since the entropy is an increasing function of $X$,
we immediately obtain
\begin{equation}
 \begin{aligned}
 &f(X_\dagger;t_\dagger)-f_g(t_\dagger) = \int_{X_g}^{X_\dagger}
 [t(X)-t_\dagger]\mathcal S'(X)\,dX>0.
 \end{aligned}
 \label{eq:boundarydagger}
\end{equation}
Indeed, a numerical evaluation of the above integral
yields
\begin{equation}
 f(X_\dagger;t_\dagger)-f_g(t_\dagger)
 \simeq3.10512\times10^{-3}.
 \label{eq:boundarydaggernum}
\end{equation}
Thus, the positive sign of the free energy difference
at the merger follows directly from the behaviour
of the temperature.

An immediate consequence of this result concerns
the different paths investigated in
Sec.~\ref{sec:pathdependence}. Along any of these
paths, we have
\begin{equation}
 X_s,X_\ell\longrightarrow X_\dagger,
 \qquad
 \tau_{\rm tr}\longrightarrow t_\dagger.
 \label{eq:boundarypathlimit}
\end{equation}
The continuity of the free energy then implies
\begin{equation}
 \lim_{\varepsilon\to0^+}\Delta f_g
 =f(X_\dagger;t_\dagger)-f_g(t_\dagger)>0.
 \label{eq:boundarygaplimit}
\end{equation}
Hence, sufficiently close to the merger, the
configuration at the minimum horizon radius has
a lower free energy than either of the two
coexisting interior configurations, irrespective
of the approach paths considered in the preceding
subsection.

This observation allows us to clarify the physical
meaning of the scaling laws derived above. If the
configuration at $X_g$ is admitted in the constrained
free energy minimization, the two interior minima
are metastable in a sufficiently small neighbourhood
of the merger. The exponents obtained in
Secs.~\ref{sec:scaling} and
\ref{sec:pathdependence} then describe the rate
at which the differences between these two
metastable configurations disappear. In particular,
the vanishing of the latent heat along these paths
cannot be taken as evidence for a globally stable
equilibrium critical point.

It is also interesting to compare the behaviour
of the free energy at the lower bound in the three
cases considered in this work. In cases I and II,
the lower bound coincides with the extremal radius,
where the black hole temperature vanishes. At any
finite positive bath temperature, we have
\begin{equation}
 \left.\frac{\partial f}{\partial X}
 \right|_{X=1/2^+}
 =-\tau\mathcal S'(1/2)<0.
 \label{eq:boundaryextremal}
\end{equation}
Consequently, the extremal configuration cannot
be a one-sided minimum of the free energy at
the transition temperature. The competition
between a boundary minimum and the two interior
minima is therefore a feature peculiar to case III
among the three regimes investigated here.

We should nevertheless recall that the existence
of a minimum admissible horizon radius follows
from the reality condition imposed by the EGUP.
This condition alone does not determine the
thermodynamic properties of a black hole which
has reached this radius. In particular, the
existence of a one-sided minimum of the constrained
free energy does not explain how a black hole
whose temperature differs from that of the heat
bath can remain at the lower bound. A dynamical
description of the final stage of evaporation
would be required to settle this issue.

Our analysis thus leads to two distinct conclusions.
The absence of a local minimum at the merger of
the three Davies points follows from the fifth-order
behaviour of the free energy and is independent
of the thermodynamic interpretation assigned to
the minimum horizon radius. The global preference
of the boundary configuration, on the other hand,
is conditional upon its inclusion among the
admissible thermodynamic states.

\section{Conclusions}
\label{sec:conclusions}

In this work, we investigated the thermodynamic properties
and phase structure of the Kehagias--Sfetsos black hole
in the presence of a minimal length and a minimal momentum.
Keeping the background geometry unchanged, we introduced
the EGUP correction to the Hawking temperature through
the ratio of the momentum uncertainties obtained from
the EGUP and the HUP. Throughout our analysis, we retained
the full solution of the saturated uncertainty relation,
which enabled us to examine both the vicinity of the
minimum horizon radius and the large radius limit.

An immediate consequence of this prescription is the
appearance of two competing length scales. One originates
from the extremal configuration of the KS black hole,
while the other is introduced by the EGUP. Depending
on their relative magnitudes, we distinguished three
different cases. For $\beta\leq1/(2\omega+\alpha)$,
the black hole can reach its extremal configuration
with vanishing temperature and heat capacity. At the
equality, however, the second derivative of the temperature
becomes singular. For $\beta>1/(2\omega+\alpha)$,
the temperature remains finite and positive at the
minimum admissible horizon radius, whereas the heat
capacity approaches zero from below. Consequently,
the vanishing of the heat capacity at the lower bound
is insufficient to establish the existence of a
thermodynamically stable remnant.

We obtained an analytical expression for the entropy
and examined the contributions of the two deformation
parameters separately. In the absence of a minimal
momentum, we showed that the cancellation condition
$\beta=4/\omega$, obtained within the first-order
approximation, remains valid for the logarithmic
correction to the area law in the large radius
expansion of the exact GUP entropy. Interestingly,
an arbitrarily small but finite minimal momentum
changes the leading behaviour of the entropy at
large horizon radii from an area dependence to a
logarithmic one. In the same limit, the heat capacity
approaches the positive finite value
$\pi(1+\sqrt{1-\alpha\beta})/\alpha$, independently
of the HL parameter $\omega$.

We then investigated the divergences of the heat
capacity in the deformation parameter space.
The undeformed KS black hole possesses a single
Davies point. The introduction of a minimal momentum
allows a second locally stable branch to appear at
large horizon radii, while the minimal length may
give rise to an additional Davies point close to
the lower bound. We showed analytically that the
number of distinct Davies points cannot exceed three
and determined the conditions under which they
coalesce. The exponent characterizing the divergence
of the heat capacity with respect to the temperature
increases from $1/2$ at a simple Davies point to
$2/3$ and $3/4$ at the merger of two and three
Davies points, respectively. These exponents remain
unchanged when the position uncertainty is identified
with an arbitrary positive multiple of the horizon
radius.

The comparison of the Helmholtz free energies revealed
an important distinction between the three cases.
In cases I and II, for $\alpha>0$, the existence
of two simple Davies points guarantees a unique
first-order phase transition between the small and
large black hole branches. In case III, however,
three Davies points may exist without an intersection
of the two locally stable free energy branches.
We derived a necessary and sufficient condition for
such an intersection and showed that the associated
latent heat remains finite as the small black hole
reaches the limit of its local stability. Before this limit is reached, the two
interior configurations become metastable if the
lower bound is included in the free energy
minimization.

Particular attention was paid to the disappearance
of the swallowtail as the Davies points approach
each other. In cases I and II, the difference between
the coexisting horizon radii, the entropy discontinuity
and the latent heat vanish with an exponent $1/2$
along the paths considered. We obtained the corresponding
amplitudes analytically and verified them by solving
the coexistence equations numerically. At the merger
of the three Davies points, the same exponent was
obtained for a continuous family of paths, although
the amplitudes depend on the path followed in the
deformation parameter space.

A closer examination of the latter case showed that
the exponent itself may also depend on the approach
to the coalescence point. In particular, for paths
of the form $B-B_{\min}(A)=K(A_\dagger-A)^\rho$,
with $K>0$ and $\rho>3/2$, we found that all three
quantities vanish with an exponent
$\gamma=\rho/2-1/4$. The numerical solutions of
the full coexistence equations confirmed the
analytical predictions $\gamma=3/4$ and $\gamma=1$
for $\rho=2$ and $\rho=5/2$, respectively.
Thus, the rate at which the two coexisting black
holes approach each other depends on how closely
the path follows the curve along which two of
the Davies points merge.

The difference between the two mergers is most apparent in the free energy. In cases I and II, the leading contribution
to the variation of the free energy is of fourth
order in $X-X_c$, with a positive coefficient.
Consequently, the two locally stable configurations
merge into a single local minimum. At the merger
of three Davies points, the leading contribution
is of fifth order in $X-X_\dagger$, giving rise
to a stationary point of inflection. Hence, even
when the entropy discontinuity and the latent heat
vanish with the same exponent in the two coalescence
processes, the thermodynamic stability of the
limiting configurations is quite different.

Finally, we examined the role of the minimum horizon
radius in the free energy comparison. In case III,
the lower bound may correspond to a one-sided local
minimum of the free energy when the temperature of
the heat bath is lower than that of the black hole
at this radius. We showed analytically that,
sufficiently close to the merger of the three
Davies points, the free energy at the lower bound
is smaller than the common free energy of the two
coexisting interior configurations. If the boundary
configuration is admitted in the constrained free
energy minimization, the scaling laws obtained in
this region describe the disappearance of the
differences between two metastable black holes.

We should point out that the EGUP determines the
minimum admissible horizon radius without specifying
the dynamics of a black hole which has reached this
radius. Whether such a configuration can persist
in contact with a heat bath at a different temperature
remains an open question. Irrespective of the
thermodynamic interpretation assigned to the lower
bound, the absence of a local minimum of the free
energy at the merger of three Davies points precludes
its identification with an ordinary equilibrium
critical point.

It would be interesting to extend the present
analysis to a KS black hole enclosed in a finite
isothermal cavity. In particular, the simultaneous
presence of the cavity radius and the length scales
associated with the two deformation parameters
may lead to further changes in the phase structure.
Such an investigation would also allow us to compare
the free energies of the black hole configurations
and the thermal radiation within the same
thermodynamic ensemble.

\end{document}